\documentclass[11pt]{article}
\usepackage[margin=1in]{geometry}
\usepackage[T1]{fontenc}
\usepackage{lmodern}
\usepackage{amsthm,amsmath,amsfonts,amssymb,bm}
\usepackage[authoryear,round]{natbib}
\usepackage{graphicx}
\usepackage{booktabs,longtable,array}
\usepackage{algorithm}
\usepackage{algpseudocode}
\usepackage{enumitem}
\usepackage{tikz}
\usetikzlibrary{positioning,arrows.meta,fit,backgrounds,calc}
\usepackage{xurl}
\usepackage[colorlinks,citecolor=blue,urlcolor=blue,linkcolor=blue]{hyperref}

\theoremstyle{plain}
\newtheorem{proposition}{Proposition}
\theoremstyle{definition}

\theoremstyle{remark}
\newtheorem{remark}{Remark}

\newcommand{\cA}{\mathcal{A}}
\newcommand{\cR}{\mathcal{R}}
\newcommand{\cS}{\mathcal{S}}
\newcommand{\cD}{\mathcal{D}}
\newcommand{\PIP}{\mathrm{PIP}}
\newcommand{\BF}{\mathrm{BF}}
\newcommand{\1}{\mathbb{1}}
\newcommand{\var}{\mathrm{Var}}
\newcommand{\E}{\mathbb{E}}
\title{Bayesian Positionwise Testing for Partial Rankings:\\ Landslide or Photo Finish at the Ballon d'Or?}
\author{Guanyu Hu\\ Department of Statistics and Probability, Michigan State University\\ \texttt{huguanyu@msu.edu}
\and Xiao Wang\\ Department of Statistics, Purdue University\\ \texttt{wangxiao@purdue.edu}}
\date{}

\begin{document}
\maketitle

\begin{abstract}
The 2025 Ballon d'Or was decided by 321 points and the 2026 edition, under identical rules and jury size, by 28. Points tables cannot show whether the jury became divided or split only over the winner. Answering this requires comparing partial rankings across editions with different nominees and journalists who differ in how closely they follow the consensus. We propose a Bayesian hierarchical generalized Mallows model that represents each ballot as stagewise deviations from an edition-specific consensus, so that agreement is measured by ballot position rather than by nominee and is comparable across editions. An outside category accommodates unranked nominees, conformity effects absorb atypical ballots, and spike-and-slab contrasts yield a global Bayes factor and position-level inclusion probabilities with false-discovery control. We establish normalization, relabeling invariance and a scale equivalence between agreement and conformity. Applied to all 200 published ballots, the model shows that agreement over the winner fell by about 20 percentage points, changes at positions three to six were probably below ten points, and journalists backing different winners did not disagree more than expected about the rest of the ballot. The 2026 photo finish reflects a dispute over the top of the ballot, not a divided jury.


\end{abstract}

\section{Introduction}

The 2026 Ballon d'Or was one of the closest votes in the award's history. Harry Kane beat Kylian Mbapp\'e by 1{,}055 points to 1{,}027, the fourth-smallest margin in seventy years \citep{espn2026,casillas2026}, and France Football's editor reported that Mbapp\'e led for much of the count \citep{zaki2026}. One year earlier, under the same rules and with a jury of the same size, Ousmane Demb\'el\'e won by 321 points and received 73 of the 100 first-place votes. The close result in 2026, followed by the release of every journalist's ballot, prompted widespread public debate. Fans reacted on social media platforms such as X \citep{onefootball2026}, while press reports examined ballots that ranked unexpected players first or omitted the leading contenders. Some commentators asked whether the award had become arbitrary \citep{goal2026}. Kane was omitted from two ballots and Mbapp\'e from three. These reactions motivate our analysis, but we do not treat them as data. A landslide followed by a photo finish suggests a simple explanation: a united jury became a divided one.

The ballots allow us to examine whether this explanation is correct. A narrow winning margin may reflect disagreement over the winner combined with broad agreement about the remaining nominees. It may also reflect a general weakening of agreement throughout the ballot. The points table cannot distinguish these possibilities. We therefore study the complete ballots rather than the final standings alone. We assemble and validate all 200 published ballots from 2025 and 2026, identify the positions at which agreement changed, and separate unusual individual ballots from changes shared across the jury. We also examine whether the jury divided into distinct camps and whether replicated juries reproduce the close result. Similar questions arise wherever a panel submits ranked ballots, as in sports awards, college polls, film prizes, grant review panels and human preference evaluations of AI systems.

The 2025 and 2026 editions use the same scoring rule and jury size, and they share 98 voting countries. However, only 16 of the 30 nominees appear in both editions. They therefore provide two comparable voting settings, not two repetitions of the same election. We treat them as focused case studies rather than a representative sample of the award's history, and our comparison is descriptive rather than causal. Point totals and first-place counts describe only parts of the ballot, and pairwise distances between ballots average over all positions and cannot locate a change. Comparing nominee-specific worths across editions is also difficult because a change in the nominee pool may be confounded with a change in voter behavior. We instead need a model in which the parameters of interest are attached to ballot positions rather than to the particular nominees occupying those positions.

Existing studies of award and contest voting have focused largely on similarity bias. Shared nationality, club or culture is associated with voting for the FIFA award \citep{coupe2018}, football awards decided by public votes \citep{kopkin2022} and the Eurovision Song Contest \citep{ginsburgh2008}. The Ballon d'Or has also been studied as a celebrity election \citep{anderson2020}. In football's player-of-the-year awards, jurors tend to favor compatriots and, to a lesser extent, players from their own continental confederation. The weaker regional preference can change more winners because many more jurors share it \citep{hu2026strength}. For the Ballon d'Or, a Bayesian mixture of experts for complete ballots separates voting styles, regional composition and journalist-nominee affinity, and evaluates how likely a different winner would be under another jury \citep{hu2026arxiv}. These studies ask why journalists vote as they do by attaching parameters to nominees and to journalist-nominee pairs. Our question is different. We attach parameters to ballot positions and ask how closely journalists agree at each position, and whether that agreement changed between two editions with different nominees.

Models for rank data provide the starting point. Mallows-type models represent rankings as noisy departures from a consensus \citep{mallows1957,fligner1986}, and multistage models describe the sequential construction of an ordering \citep{fligner1988}. Extensions address infinite and top-$k$ rankings \citep{meila2010,collas2021}, while mixtures of distance-based models describe heterogeneous groups of rankers \citep{murphy2003}. Classical concordance methods compare agreement among groups of judges \citep{kendall1939,hollander1978,feigin1986}, and social-choice theory studies how their judgments should be aggregated \citep{balinski2007}. Plackett-Luce models instead generate rankings through successive choices governed by item worths \citep{luce1959,plackett1975}. Subsequent work provides scalable inference \citep{maystre2015}, software for partial rankings \citep{turner2020}, and representations of heterogeneity through mixtures of experts, voting-bloc mixtures, grade-of-membership models, latent classes and Bayesian nonparametric models \citep{gormley2008,gormley2008jasa,gormley2009,kamakura1989,mollica2017,caron2014,johnson2020}. Bayesian ranking methods further accommodate ranker reliability, covariates, clustered opinions and incomplete lists \citep{deng2014,li2022,vitelli2018,johnson2013,montgomery2024}. These approaches are well suited to recovering item quality and preference groups. However, a global dispersion parameter cannot localize evidence at first, second or later positions, and the interpretation of the parameters depends on how omitted items and differing item sets are treated \citep{alvo2014}.

Two lines of Bayesian work on heterogeneous rankings are especially close to our question. The first explains disagreement by dividing the rankers. Mixtures of distance-based models and Plackett-Luce models assign rankers to latent groups, each with its own consensus ordering. Grade-of-membership models allow each ranker to combine several such orderings \citep{murphy2003,gormley2008jasa,gormley2009}. These models describe which groups of rankers disagree. Our model retains one consensus per edition and instead describes how agreement with that consensus varies across ballot positions. The second line of work groups the items rather than the rankers, either by clustering items into tied ranks \citep{piancastelli2025,pearce2025rank} or by jointly partitioning items and assessors into latent blocks \citep{santi2026btsbm,santi2026plblocks}. Such models are natural when the same items are ranked repeatedly, but their parameters remain tied to particular items. Our position-based parameters remain comparable when the item sets differ. Rankings can also be combined with separately reported ratings \citep{pearce2025preferences}, but Ballon d'Or points are a deterministic function of the ballot, so the rankings contain all the voting information.

We propose a Bayesian hierarchical generalized Mallows model for comparing agreement between two collections of partial rankings with different items. Given an edition-specific consensus, each ballot is represented by a sequence of stagewise deviations. At each position, a journalist either selects the best remaining consensus nominee or skips one or more of them. Position-specific agreement parameters govern these deviations, and journalist-specific conformity effects accommodate atypical ballots. Unranked nominees form an outside category, so the partial rankings do not need to be completed artificially. Spike-and-slab priors on the cross-edition contrasts allow agreement at each position to remain exactly unchanged.

The paper makes three methodological contributions. First, we construct a likelihood for partial rankings that is comparable across different item sets. Stagewise deviations and a complete outside-category factor give the position parameters a common interpretation without requiring shared nominees. We show that the likelihood is properly normalized, is unchanged when nominees are relabeled, and maps agreement parameters directly to conditional probabilities. Second, we develop Bayesian tests at the global and local levels. A Bayes factor compares the no-change model with alternatives that permit position-specific changes. Posterior inclusion probabilities, together with control of the posterior expected false discovery rate (FDR), identify the positions responsible for any change. Hierarchical conformity allows an unusual ballot to be explained by an individual journalist rather than being interpreted automatically as an edition-wide change. Third, we connect posterior computation and model assessment to the inferential claims. Collapsed indicator updates and Rao-Blackwellized inclusion probabilities reduce Monte Carlo error in the local tests. Positionwise, ballot-level and replicated-jury predictive checks, together with simulation-based calibration and a simulation study, help distinguish supported conclusions from forecasts that are more sensitive to the model.

Applied to the two awards, the model identifies where the change occurs. The Bayes factor for any change in agreement is 36.0. First place is the only position selected at a posterior expected FDR of 0.05. Its posterior inclusion probability is 0.986, and the probability that a typical journalist follows the consensus at first place falls by about 20 percentage points, with a 95\% interval of 6-33. Second place may also have declined, but the evidence is inconclusive. At positions 3-6, the posterior probability that every change is smaller than 10 percentage points is 0.87, and overall pairwise diversity is almost unchanged. Journalists who ranked Kane first and those who ranked Mbapp\'e first show no more disagreement about the rest of the ballot than the model predicts. Two-component mixtures also separate journalists mainly according to their choices at the top two positions. The 2026 photo finish therefore reflects a dispute over the top of the ballot rather than a jury that became divided throughout it.

The remainder of the paper is organized as follows. Section~\ref{sec:data} describes the ballots and the inferential questions. Section~\ref{sec:model} introduces the model, the priors, the testing procedure and its exact properties. Section~\ref{sec:sampling} describes posterior computation. Section~\ref{sec:position-results} applies the model to the 2025 and 2026 awards, examining where agreement changed, which journalists departed from the consensus, whether the jury divided into camps and whether another jury would elect the same winner. Section~\ref{sec:discussion} concludes. The Supplementary Material provides proofs, numerical details, simulation-based calibration, prior sensitivity, the simulation study, the two-camp analysis and additional results.
\section{Data and Inferential Questions}
\label{sec:data}

\subsection{Ballots and descriptive patterns}
For each edition we observe $n_t=100$ ballots of length $K=10$ from $J_t=30$ nominees, and we write $\cD$ for the 200 ballots. A ballot is an ordered list without ties and assigns $15,12,10,8,7,5,4,3,2,1$ points from first through tenth place, for 67 points in total. A journalist is identified by voting country; the individual journalist may change between years. After standardizing country names, 98 voting countries and 16 nominees appear in both editions, although neither overlap is required by the model. Every nominee appears on at least one ballot in each edition. Eight nominees receive a first-place vote in 2025 and nine in 2026.

The 2025 ballot matrix is a public English Wikipedia transcription of the France Football release; the 2026 matrix is a public French Wikipedia transcription of the corresponding release. We archived the raw sources and retained voter--country mappings. Every reconstructed ballot contains ten distinct nominees and awards exactly 67 points. For both editions, all 30 reconstructed nominee totals equal the published standings. The 2025 first-place counts also agree with the published values: Demb\'el\'e 73, Yamal 11, Vitinha 6, Salah 4, Hakimi 3, and Mbapp\'e, Kvaratskhelia and McTominay one each. These checks validate the transcription, not the statistical model. The transcribed ballots and the code that reproduces every result in the paper and the Supplementary Material are available from the authors.

Table~\ref{tab:ballot-matrix} shows six illustrative ballots, including two atypical ones, in the item-by-ballot rank-matrix format of \citet{montgomery2024}. A dash marks an unranked nominee, which is missing rank information rather than a tied last place.

\begin{table}[tbp]
\centering
\caption{Illustrative ballots in item-by-ballot rank-matrix format. Entries are positions and dashes denote unranked nominees. Three ballots are displayed per edition; the complete data contain 100 rows per edition and 30 nominee columns.}
\label{tab:ballot-matrix}
\begin{tabular}{lcccccc}
\toprule
\multicolumn{7}{l}{\textbf{2025}}\\
Voter & Demb\'el\'e & Yamal & Vitinha & Salah & Mbapp\'e & McTominay \\
\midrule
Albania & 1 & 3 & 7 & -- & 4 & -- \\
Algeria & 2 & 1 & -- & 6 & -- & -- \\
Scotland & 2 & 4 & 7 & 3 & -- & 1 \\
\midrule
\multicolumn{7}{l}{\textbf{2026}}\\
Voter & Kane & Mbapp\'e & Yamal & Rodri & Messi & Fabi\'an Ruiz \\
\midrule
South Africa & 1 & 4 & 6 & 2 & -- & -- \\
Albania & 7 & 4 & 1 & 2 & 6 & 10 \\
Ukraine & 9 & -- & 7 & 5 & -- & 1 \\
\bottomrule
\end{tabular}
\end{table}

The 2025 race was one-sided. Demb\'el\'e appears on every ballot, with 73 first places and a mean rank of 1.49, and is ranked ahead of Yamal on 82 of the 100 ballots. The 2026 race was close on individual ballots as well as in points. Kane has more first places than Mbapp\'e, 40 versus 23, but both have 64 top-three selections and similar mean ranks among the ballots that rank them, 3.04 and 2.96; of the 95 ballots ranking both, 52 put Kane ahead (Supplementary Table~\ref{supp:tab:top-two-raw} and Figure~\ref{supp:fig:expanded-analysis}). First choices also fragmented. The leading two nominees receive 84\% of first places in 2025 and 63\% in 2026. If $f_j$ is nominee $j$'s share of first places, the effective number of first-choice candidates $\exp(-\sum_jf_j\log f_j)$ rises from 2.76 to 5.30. The official winner's first-place share fell in every region with more than one voter, most sharply in Africa (Supplementary Table~\ref{supp:tab:regional-raw}); region does not enter the model and is used only descriptively.

\begin{figure}[tbp]
\centering
\includegraphics[width=\textwidth]{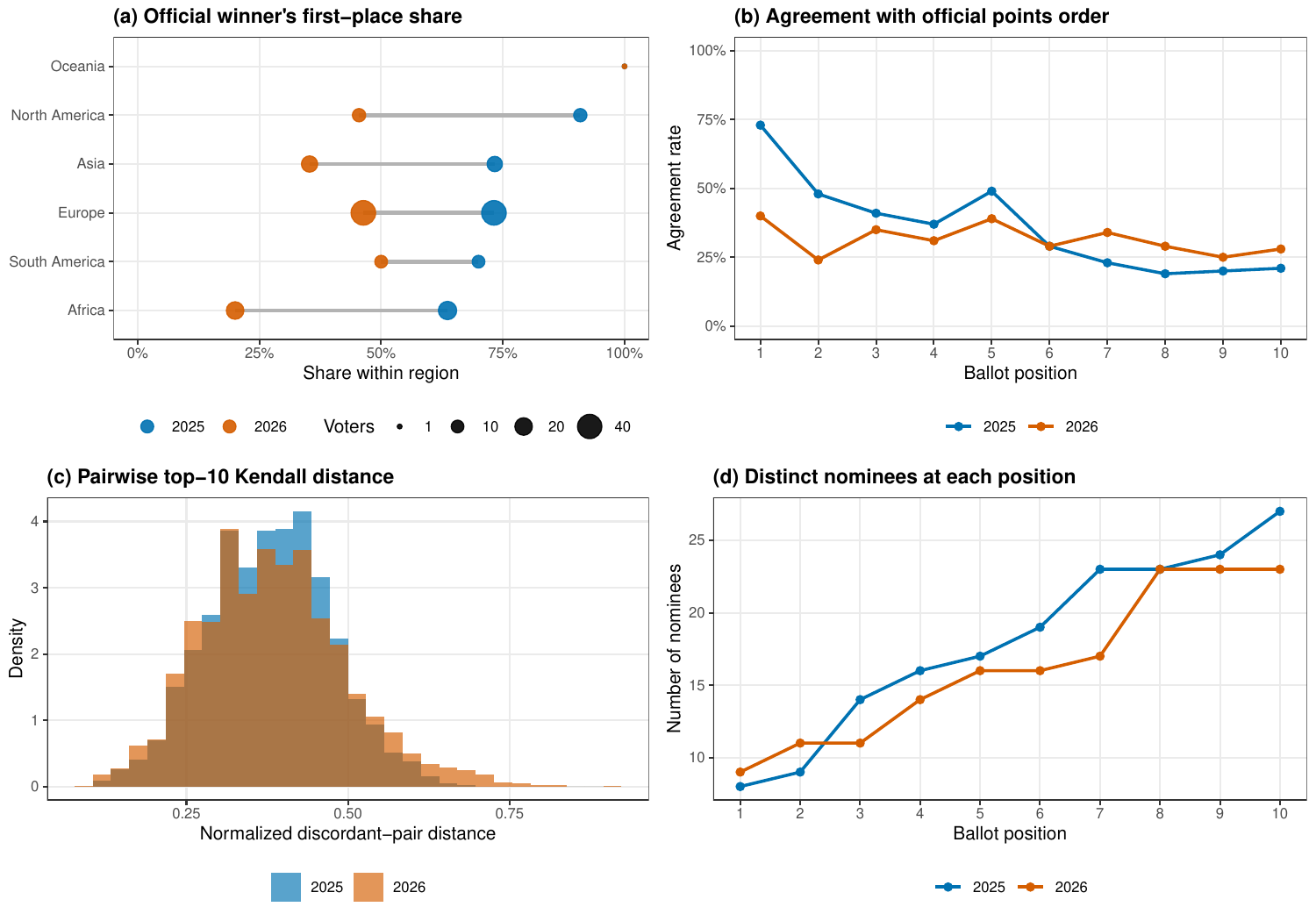}
\caption{Descriptive comparison of the 100 ballots in each edition. Panel (a) gives the official winner's first-place share in each voting region, with a segment joining the two editions; point area is the number of voters, and Oceania has one voter in each edition. Panel (b) gives the share of journalists who select the best remaining nominee in the official points order at each position. Panel (c) shows pairwise top-10 Kendall distances with tied outside nominees. Panel (d) counts distinct nominees at each position. All panels were produced with ggplot2.}
\label{fig:descriptive}
\end{figure}

Figure~\ref{fig:descriptive} compares the editions further down the ballot. Agreement with the best remaining nominee in the official points order drops from 73\% to 40\% at first place and from 48\% to 24\% at second place. Below the top the profiles overlap and sometimes reverse: agreement is 49\% versus 39\% at position five, but 23\% versus 34\% at position seven. Whole-ballot diversity barely changes. The normalized top-$K$ Kendall distance between two ballots, computed after assigning rank 11 to unranked nominees, has mean 0.377 in 2025 and 0.383 in 2026 (Supplementary Table~\ref{supp:tab:kendall-raw}), and the number of distinct nominees at each position is similar in the two years. These summaries argue against a uniform deterioration, but they cannot separate a change in agreement from a few unusual journalists, and they provide no common estimand when the nominee sets differ.

\subsection{Inferential questions}
\label{sec:questions}
These descriptive patterns motivate five inferential questions, ordered from global testing to model assessment.
\begin{enumerate}[label=Q\arabic*.,leftmargin=*,itemsep=0pt,topsep=2pt]
\item Do the complete ballots provide evidence of any change in agreement between editions, as measured by a global Bayes factor?
\item If so, which positions changed, as selected by posterior inclusion probabilities under FDR control, and by how much on the probability scale?
\item How much journalist-level heterogeneity remains after accounting for the edition-wide profile, and which ballots are atypical?
\item Did journalists who backed different winners form camps, and how often would replicated juries, or other scoring rules, produce the same winner and margin?
\item Do posterior predictive replicates reproduce positionwise agreement and victory margins well enough to support the outcome-level statements in Q4?
\end{enumerate}
Section~\ref{sec:position-results} answers Q1 and Q2 in Section~\ref{sec:change}, Q3 in Section~\ref{sec:atypical}, the camp part of Q4 in Section~\ref{sec:camps}, and the replicated-jury part of Q4 and Q5 in Section~\ref{sec:juries}.

\section{Model and Exact Properties}
\label{sec:model}

Given an edition-specific consensus, each ballot is reduced to stagewise deviations whose likelihood depends on position-specific agreement and journalist-specific conformity (Supplementary Figure~\ref{supp:fig:ba-model-diagram}).

\subsection{Ballot representation and complete likelihood}
Let $t\in\{1,2\}$ index 2025 and 2026. Journalist $i$ submits $R_{ti}=(R_{ti1},\ldots,R_{tiK})$, a ranking without ties from nominee set $\cA_t$, where $K=10$ and $|\cA_t|=J_t=30$. At position $k$, the available set is
\[
\cS_{tik}=\cA_t\setminus\{R_{ti1},\ldots,R_{ti,k-1}\},
\]
so every selected nominee is removed before the next stage. An edition consensus $\sigma_t$ is an ordered $K$-tuple $(\sigma_t(1),\ldots,\sigma_t(K))$ of distinct nominees; where a set is needed, $\sigma_t$ also denotes $\{\sigma_t(1),\ldots,\sigma_t(K)\}$. The remaining nominees form the outside set $\cR_t=\cA_t\setminus\sigma_t$. The consensus is a latent reference ordering, not a second official points table and not necessarily a marginal prediction of every journalist's list.

For $j\in\sigma_t$, write $r_t(j)$ for its consensus position, so that $\sigma_t(r_t(j))=j$, and define
\begin{equation}
m_{tik}=|\sigma_t\cap\cS_{tik}|,\qquad
V_{tik}=\begin{cases}
|\{l<r_t(R_{tik}):\sigma_t(l)\in\cS_{tik}\}|,&R_{tik}\in\sigma_t,\\
m_{tik},&R_{tik}\in\cR_t.
\end{cases}
\label{eq:deviations}
\end{equation}
Thus $V_{tik}=0$ means that the journalist selects the best remaining consensus nominee. If a consensus nominee is selected, $V_{tik}$ counts the preferred remaining consensus nominees that were skipped. An outside choice has the maximum deviation $m_{tik}$. The construction treats unranked nominees as one behaviorally distinct category rather than assigning them an artificial order.

Supplementary Section~\ref{supp:sec:worked-example} works through the construction for a short ballot.

\paragraph{Choice probabilities and complete ballot likelihood.}
Given position agreement $\theta_{tk}>0$ and journalist conformity $\lambda_{ti}>0$, define $a_{tik}=\lambda_{ti}\theta_{tk}$ and
\[
\psi(a;m)=\sum_{v=0}^m e^{-av}
=\frac{1-e^{-(m+1)a}}{1-e^{-a}},\qquad \psi(0;m)=m+1.
\]
Let $q_{tik}=|\cR_t\cap\cS_{tik}|$ be the number of available outside nominees, and let $V_{tik}(j)$ be the deviation \eqref{eq:deviations} that would result if nominee $j$ were selected at stage $k$, so that $V_{tik}=V_{tik}(R_{tik})$. The conditional probability of selecting nominee $j\in\cS_{tik}$ is
\begin{equation}
P(R_{tik}=j\mid\cS_{tik},\sigma_t,\theta_{tk},\lambda_{ti})
=\frac{e^{-a_{tik}V_{tik}(j)}}{\psi(a_{tik};m_{tik})}
q_{tik}^{-\1\{j\in\cR_t\}},
\label{eq:choice}
\end{equation}
where $\1\{\cdot\}$ is the indicator function. The outside factor is essential when updating $\sigma_t$: dropping it would alter both the total outside-category probability and the consensus posterior.

The choice probabilities \eqref{eq:choice} imply the stagewise deviation distribution
\begin{equation}
P(V_{tik}=v\mid m_{tik}=m,\lambda_{ti},\theta_{tk})
=\frac{e^{-a_{tik}v}}{\psi(a_{tik};m)},\qquad v=0,\ldots,m.
\label{eq:Vdistribution}
\end{equation}
A one-step increase in deviation multiplies the odds by $e^{-a_{tik}}$. For two remaining consensus nominees with deviations $u<v$, their probability ratio is therefore $e^{-a_{tik}(v-u)}$. Since $q_{tik}>0$, each particular outside nominee has probability $e^{-a_{tik}m_{tik}}/\{q_{tik}\psi(a_{tik};m_{tik})\}$, while the entire outside category has probability $e^{-a_{tik}m_{tik}}/\psi(a_{tik};m_{tik})$.

Conditional stagewise independence gives the ballot likelihood
\begin{equation}
L_{ti}(\sigma_t,\theta_t,\lambda_{ti})
=\prod_{k=1}^{K}
\frac{e^{-a_{tik}V_{tik}}}{\psi(a_{tik};m_{tik})}
q_{tik}^{-\1\{R_{tik}\in\cR_t\}}.
\label{eq:ballot-likelihood}
\end{equation}
On the log scale, it is convenient to separate the parameter-free outside contribution:
\begin{equation}
\log L_{ti}
=-\sum_{k=1}^{K}\left\{a_{tik}V_{tik}+\log\psi(a_{tik};m_{tik})\right\}
-\sum_{k=1}^{K}\1\{R_{tik}\in\cR_t\}\log q_{tik}.
\end{equation}
The last term does not contain $\theta$ or $\lambda$, but it does depend on $\sigma_t$ through both $q_{tik}$ and the outside indicators. It consequently cancels from likelihood ratios for agreement parameters at fixed deviations but not from consensus Metropolis ratios.

\subsection{Hierarchical contrasts, estimands, and decisions}
The position parameters satisfy
\begin{equation}
\log\theta_{1k}=\eta_k-\frac{\delta_k}{2},\qquad
\log\theta_{2k}=\eta_k+\frac{\delta_k}{2}.
\label{eq:contrast}
\end{equation}
We write $\theta_t=(\theta_{t1},\ldots,\theta_{tK})$ and $\lambda_t=(\lambda_{t1},\ldots,\lambda_{tn_t})$; symbols without a position or journalist subscript, such as $\eta$, $\delta$, $\zeta$, $\gamma$ and $\lambda$, denote the corresponding vectors, $\sigma=(\sigma_1,\sigma_2)$ and $\nu=(\nu_1,\nu_2)$, and $\bm0$ and $\bm1$ denote vectors of zeros and ones. Hence $\eta_k$ is the average of the two log-agreement parameters and $\delta_k=\log\theta_{2k}-\log\theta_{1k}$ is the edition contrast. A negative $\delta_k$ means weaker agreement in 2026. The centered parameterization allows a shared position profile to be estimated without forcing the two editions to have identical agreement.

The shared profile has
\begin{equation}
\eta_1\sim N(\mu_0,\kappa_0^2),\qquad
\eta_k\mid\eta_{k-1}\sim N(\eta_{k-1},\tau^2),\quad k=2,\ldots,K,
\end{equation}
with $\tau^2\sim\mathrm{IG}(2,0.5)$, the inverse-gamma distribution with shape 2 and scale 0.5, and with $\mu_0=0$ and $\kappa_0=1.5$. The random walk discourages implausibly abrupt changes between adjacent ballot positions while allowing the top and bottom of the profile to differ. It is a smoothing prior, not a claim that agreement must decline with $k$.

Journalists differ in how closely they track the consensus. Conditional on an edition-specific dispersion parameter $\nu_t$, we assign
\begin{gather*}
\lambda_{ti}\mid \nu_t\overset{iid}{\sim}\mathrm{Gamma}(\nu_t,\nu_t),
\qquad \log \nu_t\overset{ind}{\sim}N(\log5,1),\\
\E(\lambda_{ti}\mid \nu_t)=1,\qquad \var(\lambda_{ti}\mid \nu_t)=1/\nu_t,
\end{gather*}
where $\mathrm{Gamma}(\nu_t,\nu_t)$ is the gamma distribution with shape and rate both equal to $\nu_t$, whose density is proportional to $\lambda^{\nu_t-1}e^{-\nu_t\lambda}$ for $\lambda>0$.
The prior median of $\nu_t$ is 5, which corresponds to a coefficient of variation $\nu_t^{-1/2}=0.45$, and the central 95\% prior interval $(0.70,35.5)$ allows coefficients of variation from 0.17 to 1.19. The product $\lambda_{ti}\theta_{tk}$ determines concentration. The unit mean fixes the scale of $\theta_t$. By Proposition~\ref{prop:scale}, $\theta_{tk}$ is the mean stage-$k$ concentration of the edition-$t$ jury, and an edition-wide change in conformity is represented by $\theta_t$ rather than by $\lambda_t$. Small posterior $\lambda$ values mark atypical ballots, whereas large values indicate closer tracking of the consensus than a typical journalist. Because conformity is pooled within each edition, a few unusual rankings can be represented by small $\lambda_{ti}$ rather than by a change in $\theta_t$, although the component does not identify why a ballot is unusual. Comparing $\nu_1$ with $\nu_2$ shows whether one jury contains a larger share of atypical ballots.

The contrasts have the spike-and-slab specification
\begin{equation}
\delta_k=\gamma_k\zeta_k,\qquad
\gamma_k\mid\omega\sim\mathrm{Bern}(\omega),\qquad
\zeta_k\sim N(0,s^2),\qquad
\omega\sim\mathrm{Beta}(1,1).
\label{eq:spike-slab}
\end{equation}
When $\gamma_k=0$, the two editions have exactly the same $\theta_k$; when $\gamma_k=1$, the contrast is estimated on the log scale. Inclusion indicators are used for position-specific model uncertainty, following stochastic search ideas of \citet{george1993}, while the common $\omega$ allows multiplicity learning \citep{scott2010}.

The common slab scale is calibrated on the probability scale rather than selected only by log-parameter magnitudes. Let $\varpi_{tk}=1/\psi(\theta_{tk};K-k+1)$ denote the probability that a typical journalist ($\lambda=1$) who has followed the consensus so far selects the best remaining consensus nominee at position $k$; Proposition~\ref{prop:probability} states its properties. With $\eta_k=0$, we solve
\begin{equation}
\frac{1}{K}\sum_{k=1}^{K}
P\!\left(\left|\varpi_{2k}-\varpi_{1k}\right|>0.10\mid \zeta_k\sim N(0,s^2),\eta_k=0\right)=0.50
\end{equation}
by bisection, using 40-point Gauss--Hermite quadrature. This gives $s=0.3888$. Thus, at the reference profile, an active contrast has approximately one-in-two prior probability of producing a probability change exceeding ten percentage points, averaged over positions. This calibration makes the prior interpretable but does not remove the need for sensitivity analysis.

Finally, each $\sigma_t$ is uniform over the $J_t!/(J_t-K)!$ ordered $K$-tuples from its edition. The two consensuses are independent a priori. No player, club, nationality, region, or performance covariate enters the present model; the data are the ballots themselves.

\paragraph{Posterior estimands and decisions.}
For Q1, the global null is $\gamma=\bm0$. Let $p_{0,\mathrm{post}}=P(\gamma=\bm0\mid\cD)$ and $p_{0,\mathrm{prior}}=P(\gamma=\bm0)$. The Bayes factor comparing any-change with no-change models is
\begin{equation}
\BF_{10}=\frac{1-p_{0,\mathrm{post}}}{p_{0,\mathrm{post}}}
\Big/\frac{1-p_{0,\mathrm{prior}}}{p_{0,\mathrm{prior}}}.
\label{eq:bayes-factor}
\end{equation}
The posterior no-change probability is estimated by Rao--Blackwellization using collapsed inclusion probabilities, as detailed in Section~\ref{sec:sampling}.

For Q2, the posterior inclusion probability (PIP) of position $k$ is $\PIP_k=P(\gamma_k=1\mid\cD)$. For a selected set $\mathcal S$, the posterior expected false discovery proportion is
\begin{equation}
\widehat{\mathrm{FDR}}(\mathcal S)
=\frac{\sum_{k\in\mathcal S}(1-\PIP_k)}{\max(1,|\mathcal S|)}.
\label{eq:fdr}
\end{equation}
We evaluate nested sets in decreasing PIP order and retain the largest set whose value is at most $\alpha=0.05$. This is a finite-sample Bayesian decision rule under the fitted posterior \citep{muller2004}; it is not a claim of frequentist FDR control under misspecification.

A log-scale contrast can be difficult to interpret substantively. We therefore report
\[
\Delta\varpi_k=\varpi_{2k}-\varpi_{1k}
\]
on the conditional probability scale, together with $\varpi_{1k}$ and $\varpi_{2k}$. We also summarize the sum $\sum_k\varpi_{tk}$ as an overall reference-profile summary. It is not the expected number of official-order matches on an observed ballot.

For Q3 we summarize each $\lambda_{ti}$ and $P(\lambda_{ti}<0.5\mid\cD)$. For the replicated juries in Q4 and for Q5 we draw a posterior state, simulate complete ballots, and apply the official scoring rule and two alternatives. The \emph{same-journalists} scenario retains the journalists' conformity draws. The \emph{new-journalists-same-countries} scenario draws independent conformity effects from $\mathrm{Gamma}(\nu_t,\nu_t)$ at the posterior draw of $\nu_t$ while retaining the country roster labels. Because country is not a model covariate, the second scenario is an exchangeable-new-journalist scenario, not a country-specific generative model.

\subsection{Exact properties for the application}
The following finite-sample properties justify the probability calculations and interpretations used in the analysis; they are not claims of global identification or posterior consistency.

\begin{proposition}[Normalization and limiting voting behavior]
Suppose $J_t\ge2K$. Then every available set contains at least $J_t-2K+1\ge1$ outside nominees, and the nominee probabilities in \eqref{eq:choice} sum to one. As $a=\lambda\theta\to0$, the deviation $V$ becomes uniform on $\{0,\ldots,m\}$; each remaining consensus nominee has probability $1/(m+1)$, and the outside category has total probability $1/(m+1)$, divided equally among available outsiders. As $a\to\infty$, the probability of selecting the best remaining consensus nominee tends to one.
\label{prop:normalization}
\end{proposition}

The condition holds in both editions, where $J_t=30$ and $K=10$. The zero-concentration limit is uniform over the $m+1$ deviation categories, not over individual nominees, because the outsiders are collapsed into one category.

\begin{proposition}[Nominee relabeling and cross-edition likelihood ratios]
Fix the consensuses and apply any bijective relabeling of nominees within an edition, with the same relabeling to its consensus. Then $(V_{tik},m_{tik})$ and the outside factors are unchanged. Moreover, the likelihood ratio between any two values of $(\eta_k,\delta_k,\lambda_{ti})$ depends only on the deviation pairs $(V_{tik},m_{tik})$, not on nominee identities or $J_t$.
\label{prop:relabel}
\end{proposition}

Disjoint nominee sets therefore do not prevent a comparison of agreement. The consensus posterior still depends on the outside-count factors, which are retained in computation.

\begin{proposition}[Agreement and expected deviation]
For a typical journalist ($\lambda=1$) who has followed the consensus through position $k-1$, define
\begin{equation}
\varpi_{tk}=P(V_{tik}=0\mid\theta_{tk},m=K-k+1)=\frac{1}{\psi(\theta_{tk};K-k+1)}.
\label{eq:agreement}
\end{equation}
At $\theta_{tk}=0$, $\varpi_{tk}=1/(K-k+2)$. For $m\ge1$, $\varpi=1/\psi(a;m)$ is strictly increasing in $a$, and $\E_a(V)$ is strictly decreasing in $a$, with
\[
\frac{d}{da}\log\varpi(a;m)=\E_a(V),\qquad
\frac{d}{da}\E_a(V)=-\var_a(V)<0.
\]
Consequently, increasing either $\theta_{tk}$ or $\lambda_{ti}$ increases the probability of following the best remaining consensus nominee and decreases expected deviation.
\label{prop:probability}
\end{proposition}

The reference probability at position 10 has $m=1$, so its floor is $1/2$; the rise near the bottom of a fitted $\varpi$ curve reflects this conditioning, not more consistent journalists. We therefore compare each position across years rather than read the curve as a finishing-order probability.

\begin{proposition}[Scale equivalence of agreement and conformity]
Fix the consensuses $\sigma_1$ and $\sigma_2$. For $c_1,c_2>0$, let $\bar u=(\log c_1+\log c_2)/2$ and $\Delta u=\log c_2-\log c_1$.
(i) The map $(\eta_k,\delta_k,\lambda_{1i},\lambda_{2i})\mapsto(\eta_k-\bar u,\ \delta_k-\Delta u,\ c_1\lambda_{1i},\ c_2\lambda_{2i})$, applied for every $k$ and $i$, leaves every concentration $a_{tik}=\lambda_{ti}\theta_{tk}$, and hence the likelihood $\prod_{t,i}L_{ti}$, unchanged. The contrasts $\delta_k-\delta_l$ are invariant under the map, whereas the average contrast $\bar\delta=K^{-1}\sum_k\delta_k$ shifts by $-\Delta u$ and the average of $\log\lambda_{ti}$ over journalists in edition $t$ shifts by $\log c_t$. (ii) For $c>0$, ballots generated with agreement $c\,\theta_t$ and conformities $\lambda_{ti}\overset{iid}{\sim}\mathrm{Gamma}(\nu_t,\nu_t)$ have the same distribution as ballots generated with agreement $\theta_t$ and conformities $\lambda_{ti}\overset{iid}{\sim}\mathrm{Gamma}(\nu_t,\nu_t/c)$, whose mean is $c$. (iii) Under $\lambda_{ti}\mid \nu_t\sim\mathrm{Gamma}(\nu_t,\nu_t)$, $\E(\lambda_{ti}\theta_{tk}\mid\theta_{tk},\nu_t)=\theta_{tk}$; that is, $\theta_{tk}$ is the mean stage-$k$ concentration in the edition-$t$ jury.
\label{prop:scale}
\end{proposition}

By part (ii), the ballots cannot separate a proportional change in agreement at every position from a proportional change in every journalist's conformity. The unit-mean conformity distribution resolves this by attributing an edition-wide change to $\theta_t$, so that $\varpi_{tk}$ describes a journalist at the edition's mean concentration (part (iii)). Average posterior conformity is therefore close to one by construction, and differences in its spread are measured by $\nu_1$ and $\nu_2$. Contrasts between positions, which distinguish a localized from a uniform change, are invariant under the map in part (i), whereas the inclusion indicators test $\delta_k=0$ and rely on the normalization.

\begin{remark}[Information about a contrast near zero agreement]
For a journalist with conformity $\lambda$ at a stage with $m$ remaining consensus nominees, let $a=\lambda\theta_{tk}$. The score for $\log\theta_{tk}$ is $a\{\E_a(V)-V\}$, and the Fisher information is $a^2\var_a(V)$. Because $\delta_k$ enters $\log\theta_{1k}$ and $\log\theta_{2k}$ with coefficients $-1/2$ and $1/2$, the information about $\delta_k$ at fixed $\eta_k$ and fixed conformities is $(1/4)\sum_{t,i}a_{tik}^2\var_{a_{tik}}(V_{tik})$, with each variance computed at $m=m_{tik}$. As $\theta_{tk}\to0$, this information tends to zero, while $\var_a(V)$ tends to $m(m+2)/12$. For example, at $\theta_{tk}=0.01$, $\lambda=1$ and $m=3$, one stage contributes $0.000125$ to the information about $\log\theta_{tk}$.
\label{rem:information}
\end{remark}

When the fitted agreement at a position is near zero, the ballots therefore say little about $\delta_k$. Its inclusion probability is then determined mainly by $\omega$, and $\varpi_{1k}$ and $\varpi_{2k}$ are both close to the floor $1/(K-k+2)$.

\begin{proposition}[Prior mass of the global null]
Under $\gamma_k\mid\omega\overset{iid}{\sim}\mathrm{Bern}(\omega)$ and $\omega\sim\mathrm{Beta}(1,1)$,
\[
p_{0,\mathrm{prior}}=P(\gamma_1=\cdots=\gamma_K=0)
=\int_0^1(1-\omega)^K\,d\omega=\frac{1}{K+1}.
\]
For $K=10$, the global no-change model therefore has prior probability $1/11=0.0909$.
\label{prop:null-prior}
\end{proposition}

The $K+1$ inclusion counts are equally likely a priori, whereas each position has marginal prior inclusion probability $1/2$.

\section{Posterior Computation}
\label{sec:sampling}

The posterior is proportional to the product of the complete ballot likelihoods and the priors:
\begin{align}
p(\sigma,\eta,\zeta,\gamma,\lambda,\nu,\omega,\tau^2\mid\cD)
\propto {}& \prod_{t=1}^{2}\prod_{i=1}^{n_t}L_{ti}(\sigma_t,\theta_t,\lambda_{ti})
\times p(\sigma_1)p(\sigma_2)p(\eta\mid\tau^2)p(\tau^2) \notag\\
&\times \prod_{t=1}^{2}\Big\{p(\nu_t)\prod_{i=1}^{n_t}p(\lambda_{ti}\mid \nu_t)\Big\}
\times \prod_{k=1}^{K}\left\{p(\zeta_k)p(\gamma_k\mid\omega)\right\}p(\omega),
\end{align}
with $\theta_t$ determined by \eqref{eq:contrast} and $\delta_k=\gamma_k\zeta_k$. The outside factors are included in every $L_{ti}$.

Eight chains are started from over-dispersed values. Algorithm~\ref{alg:sampler} summarizes one iteration.

\begin{algorithm}[tbp]
\caption{Collapsed Markov chain Monte Carlo for the two-edition ballot model}
\label{alg:sampler}
\begin{algorithmic}[1]
\State Initialize $\sigma_t$, $\nu_t$, $\lambda_{ti}$, $\eta$, $\zeta$, $\gamma$, $\omega$, and $\tau^2$.
\For{each MCMC iteration}
  \For{$t=1,2$, ten times}
    \State Propose an adjacent swap, transposition, in--out exchange, or insertion for $\sigma_t$.
    \State Recompute $(V_{tik},m_{tik})$ and all outside factors; accept by Metropolis.
  \EndFor
  \For{$t=1,2$ and every journalist $i$}
    \State Update $\lambda_{ti}$ by a log-scale random-walk Metropolis step.
  \EndFor
  \State Update $\log \nu_1$ and $\log \nu_2$ by random-walk Metropolis steps.
  \State Propose $(\lambda_1,\lambda_2,\eta)\mapsto(c\lambda_1,c\lambda_2,\eta-\log c)$; accept by Metropolis.
  \For{$k=1,\ldots,K$}
    \State Update $\eta_k$ by stepping-out slice sampling.
  \EndFor
  \For{$k=1,\ldots,K$}
    \State Integrate $\zeta_k$ out by Gauss--Hermite quadrature and draw $\gamma_k$.
    \If{$\gamma_k$ changes from 0 to 1}
      \State Draw $\zeta_k$ exactly from its full conditional.
    \ElsIf{$\gamma_k=1$}
      \State Update $\zeta_k$ by slice sampling.
    \Else
      \State Set $\zeta_k=0$.
    \EndIf
  \EndFor
  \State Draw $\omega$ and $\tau^2$ from their conjugate full conditionals.
  \If{after burn-in and at the thinning interval}
    \State Store parameters, local Bayes factors, likelihood, and consensus diagnostics.
  \EndIf
\EndFor
\end{algorithmic}
\end{algorithm}

The consensus of each edition receives ten symmetric Metropolis proposals per iteration: adjacent swaps, transpositions, in--out exchanges with nominees outside the consensus, and insertions. Because the consensus prior is uniform, the acceptance ratio is the likelihood ratio, and both likelihoods contain the complete outside factor. Conformities $\lambda_{ti}$ and dispersions $\log \nu_t$ are updated by random-walk Metropolis steps on the log scale, each $\eta_k$ by slice sampling, and $\omega$ and $\tau^2$ from their conjugate full conditionals. Because the likelihood is constant along the direction identified in Proposition~\ref{prop:scale}(i), single-site updates move slowly along it; a group move in the sense of \citet{liu2000} rescales every conformity and shifts $\eta$ jointly. Supplementary Section~\ref{supp:sec:updates} gives every full conditional and acceptance ratio, together with the starting values.

\paragraph{Collapsed inclusion updates.}
The indicator update integrates over the continuous slab coefficient rather than conditioning on its current value. Let $\ell_{tk}(\theta)$ denote the stage-$k$ log likelihood summed over the journalists of edition $t$, excluding the outside factor. For position $k$, define
\[
L_{0k}=\prod_{t=1}^{2}\exp[\ell_{tk}\{\exp(\eta_k)\}]
\]
under $\gamma_k=0$, and
\[
L_{1k}(\zeta)=\prod_{t=1}^{2}
\exp[\ell_{tk}\{\exp(\eta_k+(-1)^t\zeta/2)\}]
\]
under $\gamma_k=1$. The marginal alternative likelihood is
\[
\bar L_{1k}=\int L_{1k}(\zeta)\frac{1}{\sqrt{2\pi}s}
\exp\{-\zeta^2/(2s^2)\}\,d\zeta.
\]
We evaluate the integral by 20-point Gauss--Hermite quadrature and denote the result by $\widehat{\bar L}_{1k}$ (Supplementary Section~\ref{supp:sec:updates}). The collapsed conditional inclusion probability is
\begin{equation}
\rho_k=P(\gamma_k=1\mid\eta,\lambda,\sigma,\omega,\cD)
=\frac{\omega\widehat{\bar L}_{1k}}
{\omega\widehat{\bar L}_{1k}+(1-\omega)L_{0k}}.
\end{equation}
We draw $\gamma_k\sim\mathrm{Bern}(\rho_k)$. When $\gamma_k$ switches from 0 to 1, $\zeta_k$ is drawn exactly from its full conditional; this keeps the joint update of $(\gamma_k,\zeta_k)$ invariant, which a slice step started at $\zeta_k=0$ would not.

\paragraph{Rao--Blackwellized inclusion probabilities.}
Given $(\eta,\lambda,\sigma)$, and with every $\zeta_k$ integrated out, the indicators are dependent only through $\omega$, which can also be integrated out exactly. Let $b_k=\widehat{\bar L}_{1k}/L_{0k}$ be the local Bayes factor of position $k$, $b=(b_1,\ldots,b_K)$ and $b_{-k}$ the vector $b$ without $b_k$, let $\beta_r=B(1+r,1+K-r)$, where $B(\cdot,\cdot)$ is the beta function (under the $\mathrm{Beta}(1,10)$ prior used in the sensitivity analysis, $\beta_r=B(1+r,10+K-r)$), and let $e_r(\cdot)$ be the elementary symmetric polynomial of degree $r$. Then
\begin{equation}
\begin{gathered}
P(\gamma=\bm0\mid\eta,\lambda,\sigma,\cD)=\frac{\beta_0}{\sum_{r=0}^{K}\beta_re_r(b)},\\
P(\gamma_k=1\mid\eta,\lambda,\sigma,\cD)=\frac{b_k\sum_{r=0}^{K-1}\beta_{r+1}e_r(b_{-k})}{\sum_{r=0}^{K}\beta_re_r(b)}.
\end{gathered}
\label{eq:rb-null}
\end{equation}
Averaging these quantities over the retained draws gives $\widehat p_{0,\mathrm{post}}$ and $\widehat{\PIP}_k$. Compared with averaging $\prod_k(1-\rho_k)$ over the draws, which conditions on $\omega$, the estimator removes the variability contributed by draws with small $\omega$. In the application, it halves the Monte Carlo standard error of $\log_{10}\BF_{10}$, from 0.053 to 0.027.

Supplementary Section~\ref{supp:sec:prediction-convergence} describes posterior prediction, run length and convergence diagnostics.

\section{Application to the 2025 and 2026 Ballon d'Or}
\label{sec:position-results}

\subsection{Where on the ballot did agreement change?}
\label{sec:change}
The Rao--Blackwellized posterior probability of no change at any position is 0.00277, compared with prior probability $1/11=0.0909$. Substituting these values into \eqref{eq:bayes-factor} gives $\BF_{10}=36.0$ ($\log_{10}\BF_{10}=1.56$, Monte Carlo standard error 0.03). The posterior probability of at least one decrease in 2026 is 0.995. Within the fitted model, the editions therefore differ somewhere in their agreement profiles.

The global result should not be interpreted as evidence that every position changed. The nearly equal pairwise Kendall distances and the raw position profiles already argue against that interpretation. Moreover, an average of 6.89 sampled active indicators is compatible with only one FDR-selected position. At positions where the ballots carry little information about $\delta_k$ (Remark~\ref{rem:information}), $\gamma_k$ is active with probability close to $\omega$, and active contrasts can also be small. The practical analysis must therefore localize both the size and the direction of changes on the probability scale.

\begin{figure}[tbp]
\centering
\includegraphics[width=\textwidth]{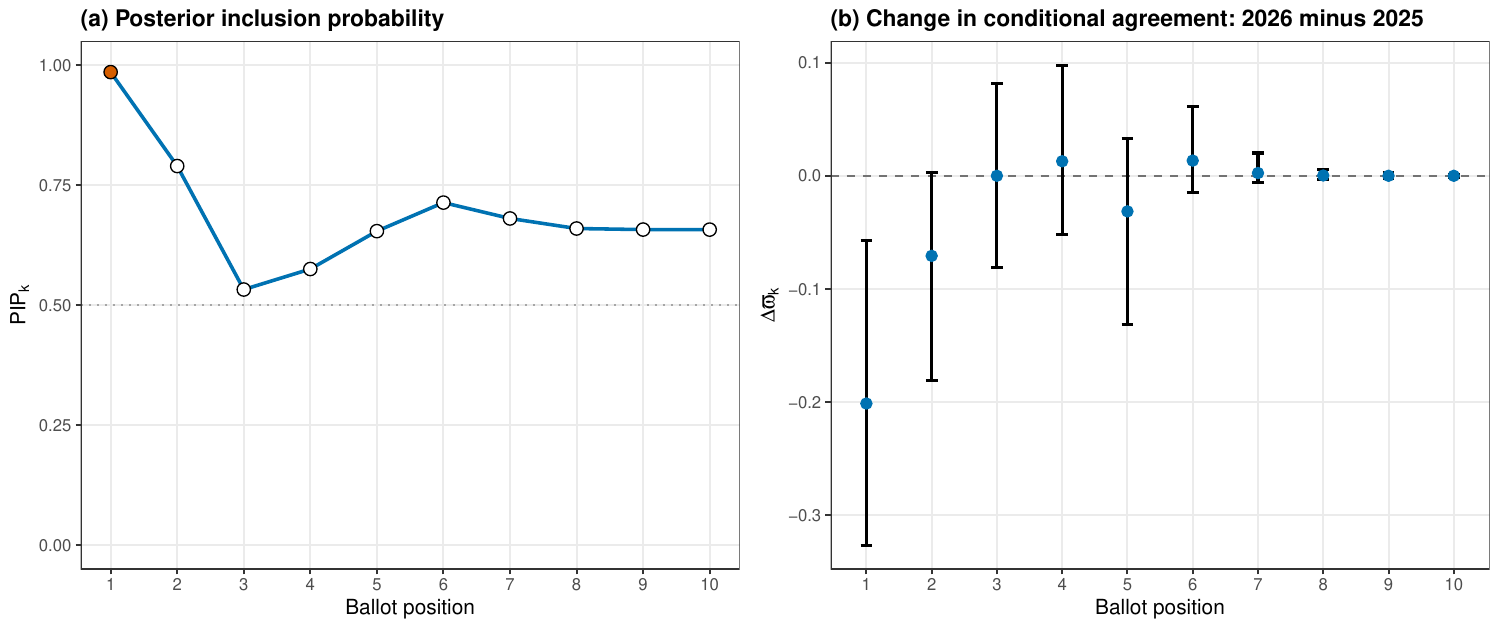}
\caption{Position-specific comparison. Panel (a) shows Rao--Blackwellized posterior inclusion probabilities; the filled point is selected at posterior FDR 0.05, and the dotted line marks the prior inclusion probability $1/2$. Panel (b) shows posterior means and 95\% intervals for $\Delta\varpi_k$. Both panels were produced with ggplot2.}
\label{fig:position-changes}
\end{figure}

\paragraph{The change is concentrated at first place.}
Figure~\ref{fig:position-changes} and Table~\ref{tab:positions-full} answer Q2 for all ten positions. First place has $\PIP_1=0.986$ and is the only position selected at posterior FDR 0.05. Typical first-place reference agreement falls from 0.646 in 2025 to 0.445 in 2026. The estimated change is $-0.201$, with 95\% posterior interval $(-0.326,-0.057)$. In simulations at this effect size, the spike-and-slab prior shrank the posterior mean toward zero and 95\% intervals covered the true first-place change in 90\% of replicates, so this interval may understate the magnitude of the change (Supplementary Section~\ref{supp:sec:simulation}). Conditional on inclusion, $P(\delta_1<0\mid\gamma_1=1,\cD)=0.999$; marginally over inclusion uncertainty, $P(\Delta\varpi_1<0\mid\cD)=0.985$.

The FDR calculation is transparent. Selecting only first place gives posterior expected FDR $1-0.9860=0.0140$. Adding second place would give
\[
\frac{(1-0.9860)+(1-0.7902)}{2}=0.1119,
\]
which exceeds 0.05. Thus second place is suggestive but not selected: its estimated change is $-0.071$, with interval $(-0.181,0.003)$. This interval includes both a substantial decrease and essentially no change. It would be misleading either to call second place unchanged or to describe it as an established decrease at the stated FDR level.

Positions 3--10 have smaller probability-scale changes and are not selected. The positive posterior means at positions 4 and 6 are also not discoveries. At positions 7--10 the posterior medians of $\theta_{tk}$ lie between 0.004 and 0.031, so the reference probabilities in both editions are close to their uniform floors $1/(K-k+2)$. By Remark~\ref{rem:information}, the ballots then carry little information about $\delta_k$. The average local log Bayes factors at these positions lie between $-0.009$ and 0.14, and inclusion probabilities of 0.66--0.68 reproduce the posterior mean of $\omega$ rather than provide evidence for or against a change. The small probability-scale changes at these positions show that agreement with the consensus is near its floor in both editions; they do not test whether $\theta_{tk}$ changed. The sum of the ten conditional agreement probabilities falls by 0.274, with interval $(-0.524,-0.023)$. This sum aggregates reference probabilities; it is not an expected count of matching players on an actual ballot.

\begin{table}[tbp]
\centering
\caption{Posterior comparison at every ballot position. Agreement is the typical-journalist reference probability in \eqref{eq:agreement}, and $\Delta\varpi_k$ is its change from 2025 to 2026 with an equal-tail 95\% posterior interval. $P(|\cdot|<0.05)$ is the posterior probability that $|\Delta\varpi_k|<0.05$; at positions 7--10 it is close to one because agreement is near its floor in both editions, not because the data show stability. Selected positions are those chosen at posterior expected FDR 0.05.}
\label{tab:positions-full}
\setlength{\tabcolsep}{4pt}
\begin{tabular}{rrrrrrrc}
\toprule
 & & \multicolumn{2}{c}{Agreement} & \multicolumn{3}{c}{$\Delta\varpi_k$} & \\
\cmidrule(lr){3-4}\cmidrule(lr){5-7}
Position & $\PIP_k$ & 2025 & 2026 & Mean & 95\% interval & $P(|\cdot|<0.05)$ & Selected \\
\midrule
1 & 0.986 & 0.646 & 0.445 & $-0.201$ & $(-0.326, -0.057)$ & 0.023 & Yes \\
2 & 0.790 & 0.413 & 0.343 & $-0.071$ & $(-0.181, 0.003)$ & 0.377 & No \\
3 & 0.533 & 0.353 & 0.353 & $0.000$ & $(-0.081, 0.082)$ & 0.843 & No \\
4 & 0.576 & 0.312 & 0.325 & $0.013$ & $(-0.051, 0.098)$ & 0.824 & No \\
5 & 0.655 & 0.357 & 0.326 & $-0.031$ & $(-0.131, 0.033)$ & 0.678 & No \\
6 & 0.714 & 0.213 & 0.227 & $0.013$ & $(-0.015, 0.061)$ & 0.943 & No \\
7 & 0.681 & 0.212 & 0.215 & $0.002$ & $(-0.006, 0.020)$ & 0.999 & No \\
8 & 0.660 & 0.255 & 0.255 & $0.0003$ & $(-0.003, 0.005)$ & 1.000 & No \\
9 & 0.658 & 0.336 & 0.336 & $0.00005$ & $(-0.002, 0.002)$ & 1.000 & No \\
10 & 0.658 & 0.502 & 0.502 & $0.00002$ & $(-0.001, 0.002)$ & 1.000 & No \\
\bottomrule
\end{tabular}
\end{table}

\paragraph{How stable were the other positions?}
Failing to select a position is not evidence that it did not change, so we also report the posterior probability that a change is smaller than a margin $\epsilon$ that we regard as negligible. With $\epsilon=0.05$, the last column of Table~\ref{tab:positions-full} gives $P(|\Delta\varpi_k|<0.05\mid\cD)=0.38$ at second place and 0.68--0.84 at positions 3--5. Jointly, the probability that every change at positions 3--6 is smaller than 10 percentage points is 0.87, and smaller than 5 percentage points is 0.46. With second place included, these probabilities fall to 0.59 and 0.20. Positions 7--10 are excluded because their changes are small whatever $\theta_{tk}$ does (Remark~\ref{rem:information}). The posterior of $\omega$ tells the same story: its mean is 0.66, so the model expects most positions to differ to some degree, and the FDR rule declines to select them because each difference is small or poorly determined, not because each is known to be zero. The supported conclusion is therefore specific. In 2026, journalists were much less united over the best nominee; second place may also have declined, though the evidence is inconclusive; and changes at positions 3--6 were probably below 10 percentage points, although changes of about 5 points cannot be excluded. The data do not support saying that all ballot positions became equally unstable. They also cannot rule out a small uniform decline: in simulations, a uniform contrast $\delta_k=-0.3$ was detected in fewer than 30\% of replicates (Supplementary Section~\ref{supp:sec:simulation}).

\paragraph{How much power does a jury of 100 give?}
With 100 ballots per edition, a first-place change of the estimated size is not detected reliably, so we examined power in simulations calibrated to the application (Supplementary Section~\ref{supp:sec:simulation}). At the posterior mean $\delta_1=-0.585$, a change of $-0.21$ in $\varpi_1$, first place was selected in 49\% of replicates. Detection rises steeply with the size of the change. At $\delta_1=-0.8$, a change of $-0.28$ and close to the lower 10\% point of the posterior of $\delta_1$, first place was selected in 92\% of replicates. At $\delta_1=-1.0$, a change of $-0.34$, it was selected in every replicate; this value reproduces on average the observed fall in first-place agreement from 73\% to 40\%, although it lies just outside the 95\% posterior interval for $\delta_1$. The limitation lies in the size of the jury rather than in the method. A two-proportion test of agreement at each of the ten positions with Bonferroni correction, the classical counterpart of searching all positions under multiplicity control, selected first place in 46\%, 77\% and 94\% of the same simulated juries. Only a test of first place alone, chosen in advance, did better at the smallest change (78\%), and the analysis did not single out first place in advance. Unchanged positions were selected in at most 6\% of replicates in any scenario. Low power therefore makes the procedure conservative: it can miss moderate changes, as it may have at second place, but a selected change, such as the one at first place, is unlikely to be spurious.

\paragraph{Sensitivity to the prior.}
Supplementary Table~\ref{supp:tab:sensitivity} repeats the analysis under twelve alternative priors, each changing one component of the baseline. Position 1 is selected at posterior FDR 0.05 under eleven of the thirteen specifications. It is not selected under the narrowest slab, $s=0.194$, where $\PIP_1=0.935$, or under $\omega\sim\mathrm{Beta}(1,10)$, which gives the global null prior probability $1/2$ and yields $\PIP_1=0.872$. Across all specifications, $\log_{10}\BF_{10}$ lies between 0.94 and 2.40 and the posterior mean of $\Delta\varpi_1$ between $-0.254$ and $-0.112$. The size of the Bayes factor depends mainly on the slab scale and on the dispersion of conformity. With $\nu_t$ fixed at 2, 5 and 20, $\log_{10}\BF_{10}$ is 1.78, 2.08 and 2.40, against 1.50 when $\nu_t$ is learned in the same four-chain runs. The row labelled ``version 1'' in that table fixes $\nu_t=5$, as in the analysis we first submitted; it gives the same selection. Because the Bayes factor depends on the prior odds of the global null, we also report posterior odds: the posterior probability of some change is 0.997 under the baseline, a posterior odds of 360 to 1, and it remains above 0.92 even when $\omega\sim\mathrm{Beta}(1,10)$ gives the global null prior probability one half. Therefore, the location and direction of the first-place change are stable across these priors, whereas the size of the Bayes factor is prior-dependent and should be read with Table~\ref{supp:tab:sensitivity}.

\begin{figure}[tbp]
\centering
\includegraphics[width=\textwidth]{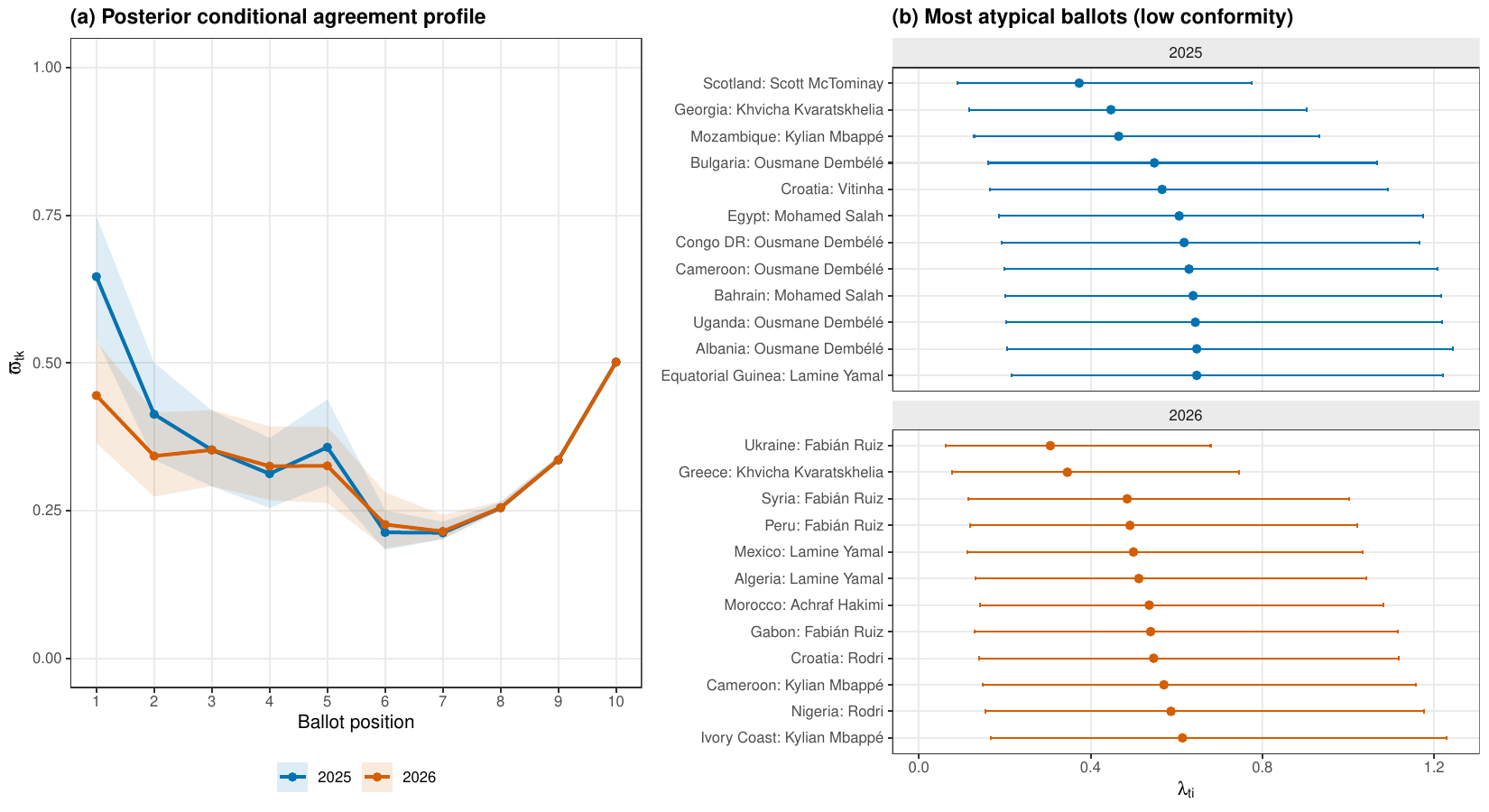}
\caption{Posterior agreement profiles and atypical ballots. Error bars in panel (b) are 95\% posterior intervals for journalist conformity. Both panels were produced with ggplot2.}
\label{fig:profiles}
\end{figure}

\paragraph{Reference profiles and posterior consensus rankings.}
Figure~\ref{fig:profiles} shows the fitted reference probabilities. The probability that first place has the highest reference agreement is 0.997 in 2025 but only 0.101 in 2026. This is a change in the shape of the leading profile. Again, the upturn near position 10 reflects the shrinking reference choice set and must not be read as a marginal rate.

Table~\ref{tab:consensus-main} gives the posterior consensus ordering. All official top-ten nominees have inclusion probability one in every retained draw, and all other nominees have inclusion probability zero. The official winner has probability one of leading the consensus in each edition. The remaining posterior uncertainty concerns the order of the lower top ten: Vitinha, Salah and Raphinha and the last three places in 2025, and Demb\'el\'e and Haaland in 2026. The consensus posterior therefore serves as a stable reference for the deviation analysis; it does not reproduce the observed uncertainty about the winner's first-place support, which is represented by $\theta_{t1}$ and $\lambda_{ti}$ instead.

\begin{table}[tbp]
\centering
\caption{Posterior consensus order. Parentheses give mean consensus position; inclusion probability is one for every displayed nominee and zero for every other nominee.}
\label{tab:consensus-main}
\begin{tabular}{clcl}
\toprule
Order & 2025 nominee (mean position) & Order & 2026 nominee (mean position) \\
\midrule
1 & Ousmane Demb\'el\'e (1.00) & 1 & Harry Kane (1.00) \\
2 & Lamine Yamal (2.00) & 2 & Kylian Mbapp\'e (2.00) \\
3 & Vitinha (3.10) & 3 & Lamine Yamal (3.00) \\
4 & Mohamed Salah (3.98) & 4 & Rodri (4.00) \\
5 & Raphinha (4.93) & 5 & Lionel Messi (5.00) \\
6 & Achraf Hakimi (6.00) & 6 & Khvicha Kvaratskhelia (6.00) \\
7 & Kylian Mbapp\'e (7.00) & 7 & Ousmane Demb\'el\'e (7.14) \\
8 & Gianluigi Donnarumma (8.60) & 8 & Erling Haaland (7.94) \\
9 & Cole Palmer (8.84) & 9 & Michael Olise (8.94) \\
10 & Nuno Mendes (9.56) & 10 & Fabi\'an Ruiz (9.97) \\
\bottomrule
\end{tabular}
\end{table}

\subsection{Which journalists departed from the consensus?}
\label{sec:atypical}

\paragraph{Which ballots depart from the consensus?}
Conformity provides a ballot-level diagnostic rather than another year-level contrast. Table~\ref{tab:atypical-detail} combines posterior $\lambda$ summaries with observed omissions and a top-10 Kendall distance to the official points order. The distance uses the same tied-outside construction as the pairwise descriptive analysis.

Scotland's 2025 ballot has the lowest posterior conformity in that edition, $\bar\lambda=0.373$ and $P(\lambda<0.5\mid\cD)=0.780$. It selects compatriot Scott McTominay first and omits five official top-ten nominees, but includes all official top three. Georgia's ballot selects compatriot Kvaratskhelia first and omits one official top-ten nominee. Mozambique selects Mbapp\'e first and omits three. These examples show that low conformity can arise from both first-place departures and lower-ballot composition; the diagnostic does not by itself establish patriotic voting.

In 2026, Ukraine has $\bar\lambda=0.306$ and $P(\lambda<0.5\mid\cD)=0.883$. It selects Fabi\'an Ruiz first, omits one official top-three nominee and four official top-ten nominees, and has distance 0.633 from the official order. Greece selects Kvaratskhelia first, omits two of the official top three and six of the official top ten, and has distance 0.622. Syria also selects Fabi\'an Ruiz first but has a smaller distance and no official top-three omissions. The combination of $\lambda$, omissions, and distance is more informative than labeling a ballot unusual solely because of its first choice.

\begin{table}[tbp]
\centering
\caption{Three least-conforming ballots per edition. $\bar\lambda$ is the posterior mean of $\lambda_{ti}$ and $P(\lambda<0.5)$ is $P(\lambda_{ti}<0.5\mid\cD)$. Top-3 and top-10 misses count omitted official nominees. Distance is normalized top-10 Kendall distance to the official points order.}
\label{tab:atypical-detail}
\begin{tabular}{llrrrrr}
\toprule
 & & & & \multicolumn{2}{c}{Misses} & \\
\cmidrule(lr){5-6}
Voter & First choice & $\bar\lambda$ & $P(\lambda<0.5)$ & Top 3 & Top 10 & Distance \\
\midrule
\multicolumn{7}{l}{2025} \\
Scotland & McTominay & 0.373 & 0.780 & 0 & 5 & 0.494 \\
Georgia & Kvaratskhelia & 0.447 & 0.636 & 0 & 1 & 0.418 \\
Mozambique & Mbapp\'e & 0.465 & 0.601 & 0 & 3 & 0.486 \\
\midrule
\multicolumn{7}{l}{2026} \\
Ukraine & Fabi\'an Ruiz & 0.306 & 0.883 & 1 & 4 & 0.633 \\
Greece & Kvaratskhelia & 0.346 & 0.818 & 2 & 6 & 0.622 \\
Syria & Fabi\'an Ruiz & 0.485 & 0.571 & 0 & 3 & 0.417 \\
\bottomrule
\end{tabular}
\end{table}

\paragraph{Atypical ballots and edition-wide change.}
Average conformity cannot show whether the first-place change reflects a larger group of atypical 2026 ballots. Because $\E(\lambda_{ti}\mid \nu_t)=1$ in both editions, an edition-wide shift in conformity is represented by $\theta_t$ (Proposition~\ref{prop:scale}). Average posterior conformity is close to one in each edition by construction. The dispersion parameters address the question of atypical ballots directly. The posterior mean of $\nu_t$ is 4.72 in 2025 and 4.02 in 2026, with 95\% intervals $(2.17,10.1)$ and $(1.94,7.98)$, and $P(\nu_2<\nu_1\mid\cD)=0.61$. These intervals are much narrower than the prior interval $(0.70,35.5)$, so the data rather than the prior determine $\nu_t$, and fixing $\nu_t$ at 2, 5 or 20 leaves the selection unchanged (Supplementary Table~\ref{supp:tab:sensitivity}). The data therefore do not indicate a larger share of atypical ballots in 2026. The first-place result is also a statement about the shape of the contrast profile, which does not depend on the scale normalization: the posterior probability that $\delta_1$ is smaller than the average of $\delta_2,\ldots,\delta_6$ is 0.989. Positions 7--10 are excluded from this average because the ballots carry little information about their contrasts (Remark~\ref{rem:information}); including them gives 0.991.

This conclusion is deliberately limited. A single scaling parameter per journalist cannot distinguish national affinity, strategic voting, information differences, or genuinely different evaluations. It also cannot represent a journalist who is conventional at the top but unusual deeper on the ballot. Those mechanisms require nominee- and position-specific covariates or residual structures.

\subsection{Did the jury divide into camps?}
\label{sec:camps}
A single consensus per edition cannot represent two camps that follow different orderings. In simulations, a camp of 40\% of journalists who exchanged the top two nominees was never detected by the positionwise contrasts (Supplementary Section~\ref{supp:sec:simulation}); such a camp lowers agreement at first place, which is what we observe. Because the public debate concerned exactly this kind of split, we examined it in two ways; Supplementary Section~\ref{supp:sec:camps} gives the details.

The first is a posterior predictive check of whether journalists who backed different winners disagree about the rest of the ballot. For each edition we divide the journalists who ranked one of the official top two first into two groups and compute, over the other 28 nominees, the sum of squared differences between the two groups' mean official points. In 2026, Kane's 40 first-place voters and Mbapp\'e's 23 give 11.0, against a replicated median of 6.9 with 95\% predictive interval $(2.6,17.1)$, so the posterior predictive $p$-value is 0.18. For Demb\'el\'e's and Yamal's first-place voters in 2025, the values are 11.2, 7.1, $(2.5,17.5)$ and 0.17. In neither edition do the two groups disagree about the remaining nominees more than the single-consensus model predicts.

The second fits two-component mixtures of the generalized Mallows model, in which each component has its own consensus, agreement profile and $\mathrm{Gamma}(\nu,\nu)$ conformity distribution. We fit them by maximum likelihood from 22 starting values and compare them with one component by the Bayesian information criterion (BIC), whose difference approximates $-2$ times the log Bayes factor \citep{kass1995}. Two components are strongly preferred in both editions, and more strongly in 2025 (BIC difference $-142$) than in 2026 ($-79$). A single consensus with gamma conformity therefore understates the heterogeneity among journalists in both years, not only in the photo finish. In 2026, one component (weight 0.54) has Kane first and high conformity ($\nu=17.7$), and the other (weight 0.46) has Mbapp\'e first and low conformity ($\nu=2.7$). Both place Yamal, Rodri and Messi third to fifth in the same order. Their agreement parameters differ below fifth place: they are near zero from sixth place in the Mbapp\'e-led component but remain moderate at sixth and seventh place ($\theta=0.50$ and $0.22$) in the Kane-led component. Membership follows first choice only loosely: the mean posterior probability of belonging to the Mbapp\'e-led component is 0.55 for journalists who ranked Mbapp\'e first, 0.26 for those who ranked Kane first and 0.62 for the rest. The mixture therefore describes a split over the top two together with a group of less conforming journalists, not two camps with different views of the whole ballot. This agrees with the positionwise analysis, but the better fit of the mixture matters for predicting outcomes, as Section~\ref{sec:juries} shows.

\subsection{Would another jury elect the same winner?}
\label{sec:juries}
The replicated-jury results in this section are exploratory. They describe what the fitted single-consensus model implies, and their credibility depends on how well the model reproduces the observed margins, which we check at the end of the section.

\begin{figure}[tbp]
\centering
\includegraphics[width=\textwidth]{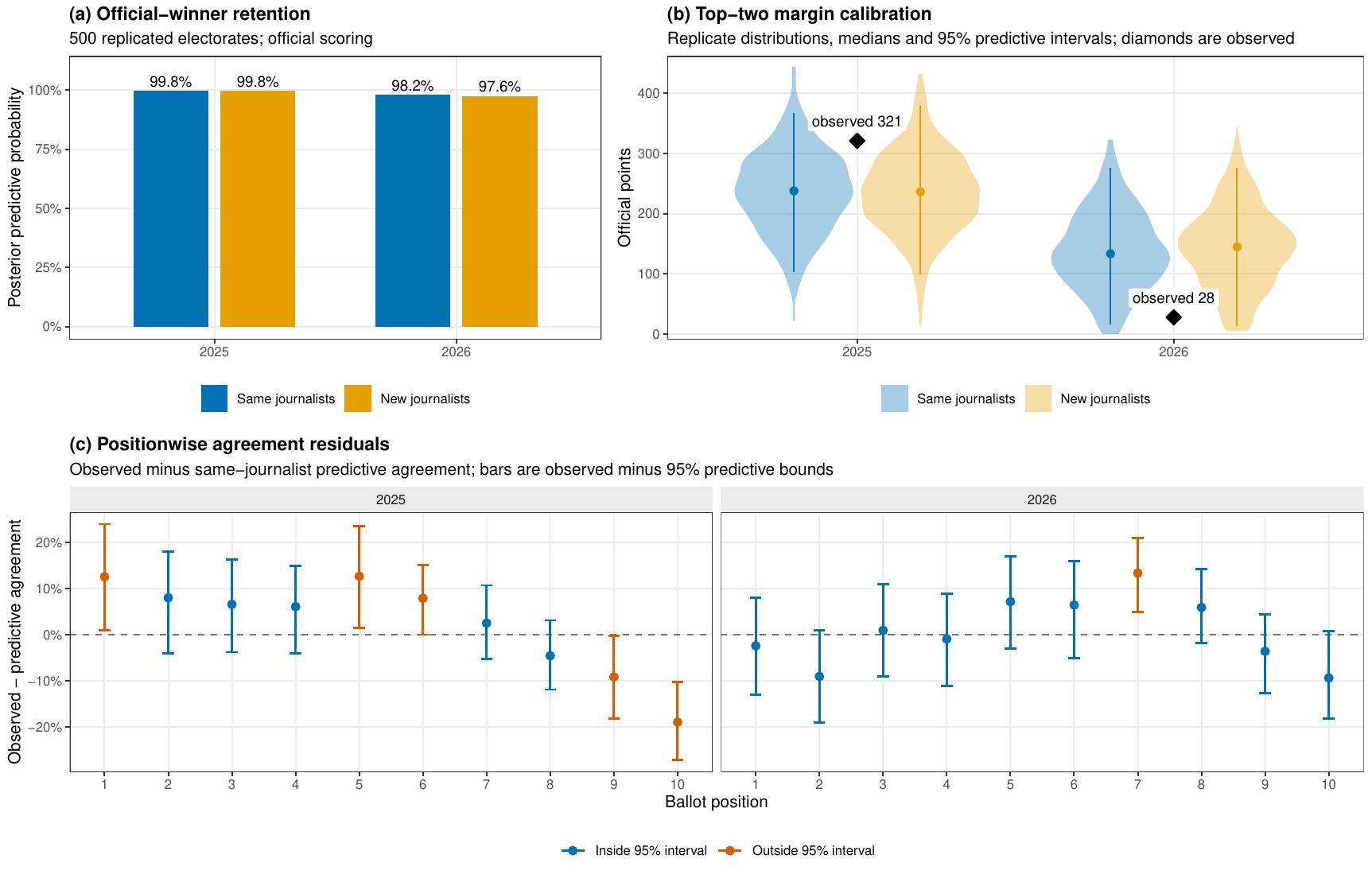}
\caption{Replicated-jury outcomes and model calibration, all produced with ggplot2. Panel (a) reports official-winner retention under same- and new-journalist scenarios. Panel (b) shows the replicated top-two margins, with medians, 95\% predictive intervals and the observed margins (diamonds). Panel (c) shows observed agreement minus same-journalist predictive agreement at each position. Bars are observed values minus the predictive 95\% bounds, so a bar that does not cross zero flags a discrepancy. Predictive probabilities are scenario outputs conditional on the fitted model, not assumption-free frequencies.}
\label{fig:juries}
\end{figure}

\paragraph{Winner retention under alternative electorates and scoring rules.}
Figure~\ref{fig:juries} and Supplementary Table~\ref{supp:tab:jury-scenarios} report 500 replicated electorates per posterior scenario. Demb\'el\'e wins 99.8\% of 2025 replicates under both scenarios; under the same-journalists scenario he wins 99.8\% with equal-weight Borda and every replicate with plurality. Kane wins 98.2\% of 2026 replicates with the same journalists and 97.6\% with new journalists; Mbapp\'e wins the remainder. Under the same-journalists scenario, Kane wins 95.6\% using equal-weight Borda and 99.4\% using plurality.

The scoring-rule comparison has a direct interpretation. Kane's 40 first places give him an advantage under plurality, while Mbapp\'e's stronger second- and fifth-place support makes equal-weight Borda relatively less favorable to Kane than plurality. These are model-based re-votes under fixed conditions, not causal effects of replacing journalists or changing the scoring rule.

\paragraph{Positionwise predictive checks reveal where the model is less adequate.}
Winner probabilities alone would give an overconfident impression of model adequacy. Table~\ref{tab:predictive-position} compares observed agreement with same-journalist replicated agreement at every position. Five observed 2025 values lie outside their 95\% predictive intervals: positions 1, 5, 6, 9, and 10, with position 6 only just above its upper limit. In 2026, position 7 lies outside. At the top of the 2025 ballot observed agreement exceeds the replicates, whereas at its bottom the replicates exceed observed agreement.

The top-place checks are informative in different ways. In 2025, observed first-place agreement is 0.730, above the replicated mean 0.604 and just above the interval's upper limit 0.720. In 2026, observed first-place agreement is 0.400 and lies comfortably inside the interval $(0.320,0.530)$. Thus the model captures the much weaker 2026 leading agreement reasonably well even though it does not reproduce the exact 2025 landslide profile. At position 10, observed agreement is 0.178 in 2025 and 0.278 in 2026, compared with replicated means of 0.367 and 0.372; the 2025 value lies outside its interval and the 2026 value at its lower edge. This is direct evidence of understated deep-ballot variability.

\begin{table}[tbp]
\centering
\caption{Observed versus same-journalist posterior predictive agreement. Mean and 95\% interval refer to the predictive distribution. Bold observed values lie outside the interval.}
\label{tab:predictive-position}
\begin{tabular}{rrrrrrr}
\toprule
 & \multicolumn{3}{c}{2025} & \multicolumn{3}{c}{2026} \\
\cmidrule(lr){2-4}\cmidrule(lr){5-7}
Position & Observed & Mean & 95\% interval & Observed & Mean & 95\% interval \\
\midrule
1 & \textbf{0.730} & 0.604 & (0.490, 0.720) & 0.400 & 0.424 & (0.320, 0.530) \\
2 & 0.480 & 0.400 & (0.300, 0.520) & 0.240 & 0.330 & (0.230, 0.430) \\
3 & 0.413 & 0.346 & (0.250, 0.450) & 0.350 & 0.340 & (0.240, 0.440) \\
4 & 0.370 & 0.309 & (0.220, 0.410) & 0.310 & 0.319 & (0.220, 0.420) \\
5 & \textbf{0.485} & 0.358 & (0.250, 0.470) & 0.390 & 0.318 & (0.220, 0.420) \\
6 & \textbf{0.291} & 0.211 & (0.140, 0.290) & 0.290 & 0.225 & (0.130, 0.340) \\
7 & 0.228 & 0.202 & (0.120, 0.280) & \textbf{0.340} & 0.206 & (0.130, 0.290) \\
8 & 0.192 & 0.237 & (0.160, 0.310) & 0.292 & 0.233 & (0.150, 0.310) \\
9 & \textbf{0.198} & 0.289 & (0.200, 0.380) & 0.254 & 0.289 & (0.210, 0.380) \\
10 & \textbf{0.178} & 0.367 & (0.280, 0.450) & 0.278 & 0.372 & (0.270, 0.460) \\
\bottomrule
\end{tabular}
\end{table}

\paragraph{Margins and winner retention.}
Replicate-level margins give predictive intervals (Figure~\ref{fig:juries}(b)). With the same journalists, the median replicated top-two margin in 2025 is 238 points, with 95\% predictive interval $(103,367)$, and the observed 321 lies in the upper tail, with $P(\text{margin}\ge321)=0.10$. In 2026 the median is 134, with interval $(16,276)$. The observed 28 lies inside the interval but in its lower tail: the posterior predictive probability of a margin of 28 points or less is 0.044 with the same journalists and 0.056 with new journalists. The model thus treats the photo finish as unusual for its own jury, and its typical 2026 margin is about five times the observed one.

The mixture analysis of Section~\ref{sec:camps} points to a cause. Plug-in simulations from the fitted models give a median 2026 margin of 136 points, with 95\% interval $(11,260)$, for one component, close to the posterior predictive distribution, and 63 points, with interval $(4,185)$, for two components, for which the observed margin is at the 25th percentile. The two-component model retains Kane in 82\% of replicated juries, compared with 96\% for one component and 98.2\% in the posterior predictive. A single consensus makes almost every journalist treat Kane as the reference winner, which widens the replicated margins and inflates winner retention. In 2025 both models place the observed margin in the upper part of the predictive distribution, at the 88th and 82nd percentiles.

Consequently, the 2026 winner-retention probabilities describe the single-consensus model; they are not calibrated forecasts. A model that represents the split over the top two gives a materially lower retention probability, closer to what a 28-point margin suggests. The outside category and independent stagewise choices may also understate correlated departures deeper on the ballot, where the positionwise checks fail. The robust conclusion is the location and direction of the first-place change. Forecasts of outcomes require a model that reproduces both the positionwise profile and the joint top-two margin.

\section{Discussion}
\label{sec:discussion}
We developed a Bayesian hierarchical generalized Mallows model that compares agreement between two collections of partial rankings with different nominees, using stagewise deviations whose parameters keep their meaning at each ballot position across editions. Spike-and-slab contrasts then give a global Bayes factor, position-level inclusion probabilities and effects on the probability scale. Applied to all 200 published ballots, the model gives a Bayes factor of 36.0 and selects only first place, where agreement falls by about 20 percentage points. Second place may also have declined, the changes at positions 3--6 are probably below ten percentage points, and journalists who backed different winners do not disagree about the rest of the ballot more than the model predicts. The 2026 photo finish therefore reflects a dispute over the top of the ballot, not a jury that became divided throughout it.

The analysis has four main limitations. First, it is descriptive and uses only two editions. Second, a single consensus per edition understates heterogeneity: two-component mixtures fit better in both editions, and the single-consensus model overstates the 2026 margin and Kane's chance of winning again, so its replicated-jury probabilities are not calibrated forecasts. Third, a jury of 100 gives limited power. A first-place change of the estimated size was detected in about half of simulated replicates, no more often than by a Bonferroni-corrected classical test, so failing to select a position is not evidence of stability. Fourth, the size of the Bayes factor depends on the slab scale, the inclusion prior and the conformity dispersion (Supplementary Section~\ref{supp:sec:sensitivity}), although the location of the change does not.

Ballots from more editions, linked to individual journalists where possible, would allow a hierarchical model of agreement over time that pools information, increases power and supports priors calibrated on earlier editions. Combining mixtures of consensus orderings, which have identified voting blocs in other ranked elections \citep{murphy2003,gormley2008jasa}, with the positionwise contrasts developed here could represent the split over the top two nominees and give better calibrated forecasts of victory margins.

\bibliographystyle{plainnat}
\bibliography{references}

@book{alvo2014,
  author    = {Alvo, M. and Yu, P. L. H.},
  title     = {{Statistical Methods for Ranking Data}},
  publisher = {Springer},
  address   = {New York},
  year      = {2014}
}

@article{anderson2020,
  author  = {Anderson, C. J. and Arrondel, L. and Blais, A. and Daoust, J.-F. and Laslier, J.-F. and {Van der Straeten}, K.},
  title   = {{Messi, Ronaldo, and the politics of celebrity elections: voting for the best soccer player in the world}},
  journal = {Perspectives on Politics},
  volume  = {18},
  number  = {1},
  pages   = {91--110},
  year    = {2020}
}

@article{balinski2007,
  author  = {Balinski, M. and Laraki, R.},
  title   = {{A theory of measuring, electing, and ranking}},
  journal = {Proceedings of the National Academy of Sciences},
  volume  = {104},
  number  = {21},
  pages   = {8720--8725},
  year    = {2007}
}

@article{caron2014,
  author  = {Caron, F. and Teh, Y. W. and Murphy, T. B.},
  title   = {{Bayesian nonparametric Plackett--Luce models for the analysis of preferences for college degree programmes}},
  journal = {The Annals of Applied Statistics},
  volume  = {8},
  number  = {2},
  pages   = {1145--1181},
  year    = {2014}
}

@misc{casillas2026,
  author       = {Casillas, R.},
  title        = {{2026 Ballon d'Or voting breakdown revealed: Kane defeats Mbapp{\'e} by slimmest of margins}},
  howpublished = {\emph{Sports Illustrated}, October 31},
  url          = {https://www.si.com/soccer/2026-ballon-dor-voting-breakdown-revealed-kane-defeats-mbappe-slimmest-margins},
  year         = {2026}
}

@inproceedings{collas2021,
  author    = {Collas, F. and Irurozki, E.},
  title     = {{Concentric mixtures of Mallows models for top-$k$ rankings: sampling and identifiability}},
  booktitle = {Proceedings of the 38th International Conference on Machine Learning},
  series    = {Proceedings of Machine Learning Research},
  volume    = {139},
  year      = {2021}
}

@article{coupe2018,
  author  = {Coup{\'e}, T. and Gergaud, O. and Noury, A.},
  title   = {{Biases and strategic behaviour in performance evaluation: the case of the FIFA's best soccer player award}},
  journal = {Oxford Bulletin of Economics and Statistics},
  volume  = {80},
  number  = {2},
  pages   = {358--379},
  year    = {2018}
}

@article{deng2014,
  author  = {Deng, K. and Han, S. and Li, K. J. and Liu, J. S.},
  title   = {{Bayesian aggregation of order-based rank data}},
  journal = {Journal of the American Statistical Association},
  volume  = {109},
  number  = {507},
  pages   = {1023--1039},
  year    = {2014}
}

@misc{espn2026,
  author       = {{ESPN News Services}},
  title        = {{2026 Ballon d'Or results: Kane beat Mbapp{\'e} by one of smallest margins in history}},
  howpublished = {\emph{ESPN}, October 30},
  url          = {https://www.espn.com/soccer/story/_/id/50330001/2026-ballon-dor-results-men-full-women-votes-kane-mbappe},
  year         = {2026}
}

@article{feigin1986,
  author  = {Feigin, P. D. and Alvo, M.},
  title   = {{Intergroup diversity and concordance for ranking data: an approach via metrics for permutations}},
  journal = {The Annals of Statistics},
  volume  = {14},
  number  = {2},
  pages   = {691--707},
  year    = {1986}
}

@article{fligner1986,
  author  = {Fligner, M. A. and Verducci, J. S.},
  title   = {{Distance based ranking models}},
  journal = {Journal of the Royal Statistical Society: Series B (Methodological)},
  volume  = {48},
  number  = {3},
  pages   = {359--369},
  year    = {1986}
}

@article{fligner1988,
  author  = {Fligner, M. A. and Verducci, J. S.},
  title   = {{Multistage ranking models}},
  journal = {Journal of the American Statistical Association},
  volume  = {83},
  number  = {403},
  pages   = {892--901},
  year    = {1988}
}

@article{george1993,
  author  = {George, E. I. and McCulloch, R. E.},
  title   = {{Variable selection via Gibbs sampling}},
  journal = {Journal of the American Statistical Association},
  volume  = {88},
  number  = {423},
  pages   = {881--889},
  year    = {1993}
}

@article{ginsburgh2008,
  author  = {Ginsburgh, V. and Noury, A. G.},
  title   = {{The Eurovision Song Contest. Is voting political or cultural?}},
  journal = {European Journal of Political Economy},
  volume  = {24},
  number  = {1},
  pages   = {41--52},
  year    = {2008}
}

@misc{goal2026,
  author       = {{Goal}},
  title        = {{The strangest votes in the Ballon d'Or: has the award turned into a hoax driven by whims?}},
  howpublished = {\emph{Goal}, October 31},
  url          = {https://www.goal.com/en/news/the-strangest-votes-in-the-ballon-d-or-has-the-award-turned-into-a-hoax-driven-by-whims/bltbebf88cc2faef824},
  year         = {2026}
}

@article{gormley2008,
  author  = {Gormley, I. C. and Murphy, T. B.},
  title   = {{A mixture of experts model for rank data with applications in election studies}},
  journal = {The Annals of Applied Statistics},
  volume  = {2},
  number  = {4},
  pages   = {1452--1477},
  year    = {2008}
}

@article{gormley2008jasa,
  author  = {Gormley, I. C. and Murphy, T. B.},
  title   = {{Exploring voting blocs within the Irish electorate: a mixture modeling approach}},
  journal = {Journal of the American Statistical Association},
  volume  = {103},
  number  = {483},
  pages   = {1014--1027},
  year    = {2008}
}

@article{gormley2009,
  author  = {Gormley, I. C. and Murphy, T. B.},
  title   = {{A grade of membership model for rank data}},
  journal = {Bayesian Analysis},
  volume  = {4},
  number  = {2},
  pages   = {265--295},
  year    = {2009}
}

@article{hollander1978,
  author  = {Hollander, M. and Sethuraman, J.},
  title   = {{Testing for agreement between two groups of judges}},
  journal = {Biometrika},
  volume  = {65},
  number  = {2},
  pages   = {403--411},
  year    = {1978}
}

@misc{hu2026arxiv,
  author       = {Hu, G. and Wang, X.},
  title        = {{Close races and similarity bias: a Bayesian analysis of the ranked ballots for the Ballon d'Or}},
  howpublished = {arXiv:2610.36175 [stat.AP]},
  url          = {https://arxiv.org/abs/2610.36175},
  year         = {2026}
}

@misc{hu2026strength,
  author       = {Hu, G. and Wang, X.},
  title        = {{Strength in numbers: how widely shared preferences outweigh stronger ones in football's player awards}},
  howpublished = {arXiv:2611.40013 [stat.AP]},
  url          = {https://arxiv.org/abs/2611.40013},
  year         = {2026}
}

@article{johnson2013,
  author  = {Johnson, T. R. and Kuhn, K. M.},
  title   = {{Bayesian Thurstonian models for ranking data using JAGS}},
  journal = {Behavior Research Methods},
  volume  = {45},
  pages   = {857--872},
  year    = {2013}
}

@article{johnson2020,
  author  = {Johnson, S. R. and Henderson, D. A. and Boys, R. J.},
  title   = {{Revealing subgroup structure in ranked data using a Bayesian WAND}},
  journal = {Journal of the American Statistical Association},
  volume  = {115},
  number  = {532},
  pages   = {1888--1901},
  year    = {2020}
}

@article{kamakura1989,
  author  = {Kamakura, W. A. and Russell, G. J.},
  title   = {{A probabilistic choice model for market segmentation and elasticity structure}},
  journal = {Journal of Marketing Research},
  volume  = {26},
  number  = {4},
  pages   = {379--390},
  year    = {1989}
}

@article{kass1995,
  author  = {Kass, R. E. and Raftery, A. E.},
  title   = {{Bayes factors}},
  journal = {Journal of the American Statistical Association},
  volume  = {90},
  number  = {430},
  pages   = {773--795},
  year    = {1995}
}

@article{kendall1939,
  author  = {Kendall, M. G. and {Babington Smith}, B.},
  title   = {{The problem of $m$ rankings}},
  journal = {The Annals of Mathematical Statistics},
  volume  = {10},
  number  = {3},
  pages   = {275--287},
  year    = {1939}
}

@article{kopkin2022,
  author  = {Kopkin, N. and Roberts, A.},
  title   = {{Biases in elections with well-informed voters: evidence from public voting for football awards}},
  journal = {Social Science Quarterly},
  volume  = {103},
  number  = {7},
  pages   = {1551--1571},
  year    = {2022}
}

@article{li2022,
  author  = {Li, X. and Yi, D. and Liu, J. S.},
  title   = {{Bayesian analysis of rank data with covariates and heterogeneous rankers}},
  journal = {Statistical Science},
  volume  = {37},
  number  = {1},
  pages   = {1--23},
  year    = {2022}
}

@article{liu2000,
  author  = {Liu, J. S. and Sabatti, C.},
  title   = {{Generalised Gibbs sampler and multigrid Monte Carlo for Bayesian computation}},
  journal = {Biometrika},
  volume  = {87},
  number  = {2},
  pages   = {353--369},
  year    = {2000}
}

@book{luce1959,
  author    = {Luce, R. D.},
  title     = {{Individual Choice Behavior: A Theoretical Analysis}},
  publisher = {Wiley},
  address   = {New York},
  year      = {1959}
}

@article{mallows1957,
  author  = {Mallows, C. L.},
  title   = {{Non-null ranking models. I}},
  journal = {Biometrika},
  volume  = {44},
  number  = {1/2},
  pages   = {114--130},
  year    = {1957}
}

@inproceedings{maystre2015,
  author    = {Maystre, L. and Grossglauser, M.},
  title     = {{Fast and accurate inference of Plackett--Luce models}},
  booktitle = {Advances in Neural Information Processing Systems 28},
  pages     = {172--180},
  year      = {2015}
}

@article{meila2010,
  author  = {Meil{\u{a}}, M. and Bao, L.},
  title   = {{An exponential model for infinite rankings}},
  journal = {Journal of Machine Learning Research},
  volume  = {11},
  pages   = {3481--3518},
  year    = {2010}
}

@article{mollica2017,
  author  = {Mollica, C. and Tardella, L.},
  title   = {{Bayesian Plackett--Luce mixture models for partially ranked data}},
  journal = {Psychometrika},
  volume  = {82},
  number  = {2},
  pages   = {442--458},
  year    = {2017}
}

@article{montgomery2024,
  author  = {Montgomery, L. E. and Bradford, N. and Lee, M. D.},
  title   = {{The wisdom of the crowd with partial rankings: a Bayesian approach implementing the Thurstone model in JAGS}},
  journal = {Behavior Research Methods},
  volume  = {56},
  number  = {7},
  pages   = {8091--8104},
  year    = {2024}
}

@article{muller2004,
  author  = {M{\"u}ller, P. and Parmigiani, G. and Robert, C. and Rousseau, J.},
  title   = {{Optimal sample size for multiple testing: the case of gene expression microarrays}},
  journal = {Journal of the American Statistical Association},
  volume  = {99},
  number  = {468},
  pages   = {990--1001},
  year    = {2004}
}

@article{murphy2003,
  author  = {Murphy, T. B. and Martin, D.},
  title   = {{Mixtures of distance-based models for ranking data}},
  journal = {Computational Statistics \& Data Analysis},
  volume  = {41},
  number  = {3--4},
  pages   = {645--655},
  year    = {2003}
}

@misc{onefootball2026,
  author       = {{OneFootball}},
  title        = {{Social media erupts over 2026 Ballon d'Or: ``Cry harder, Mbapp{\'e}''}},
  howpublished = {\emph{OneFootball}, October 26},
  url          = {https://onefootball.com/en/news/social-media-erupts-over-2026-ballon-dor-cry-harder-mbappe-43678162},
  year         = {2026}
}

@article{pearce2025rank,
  author  = {Pearce, M. and Erosheva, E. A.},
  title   = {{Bayesian rank-clustering}},
  journal = {Psychometrika},
  volume  = {90},
  number  = {3},
  pages   = {904--931},
  year    = {2025}
}

@article{pearce2025preferences,
  author  = {Pearce, M. and Erosheva, E. A.},
  title   = {{Modeling preferences: a Bayesian mixture of finite mixtures for rankings and ratings}},
  journal = {Journal of the American Statistical Association},
  volume  = {120},
  number  = {551},
  pages   = {1621--1632},
  year    = {2025}
}

@article{piancastelli2025,
  author  = {Piancastelli, L. S. C. and Friel, N.},
  title   = {{The clustered Mallows model}},
  journal = {Statistics and Computing},
  volume  = {35},
  number  = {1},
  pages   = {21},
  year    = {2025}
}

@article{plackett1975,
  author  = {Plackett, R. L.},
  title   = {{The analysis of permutations}},
  journal = {Journal of the Royal Statistical Society: Series C (Applied Statistics)},
  volume  = {24},
  number  = {2},
  pages   = {193--202},
  year    = {1975}
}

@article{santi2026btsbm,
  author  = {Santi, L. and Friel, N.},
  title   = {{The Bradley--Terry stochastic block model}},
  journal = {The Annals of Applied Statistics},
  volume  = {20},
  number  = {2},
  pages   = {1766--1787},
  year    = {2026}
}

@misc{santi2026plblocks,
  author       = {Santi, L. and Friel, N. and Vitelli, V.},
  title        = {{Bayesian Plackett--Luce latent block models for ranked data}},
  howpublished = {arXiv:2607.26949 [stat.ME]},
  year         = {2026}
}

@article{scott2010,
  author  = {Scott, J. G. and Berger, J. O.},
  title   = {{Bayes and empirical-Bayes multiplicity adjustment in the variable-selection problem}},
  journal = {The Annals of Statistics},
  volume  = {38},
  number  = {5},
  pages   = {2587--2619},
  year    = {2010}
}

@misc{talts2018,
  author       = {Talts, S. and Betancourt, M. and Simpson, D. and Vehtari, A. and Gelman, A.},
  title        = {{Validating Bayesian inference algorithms with simulation-based calibration}},
  howpublished = {arXiv:1804.06788},
  year         = {2018}
}

@article{turner2020,
  author  = {Turner, H. L. and {van Etten}, J. and Firth, D. and Kosmidis, I.},
  title   = {{Modelling rankings in R: the PlackettLuce package}},
  journal = {Computational Statistics},
  volume  = {35},
  pages   = {1027--1057},
  year    = {2020}
}

@article{vehtari2021,
  author  = {Vehtari, A. and Gelman, A. and Simpson, D. and Carpenter, B. and B{\"u}rkner, P.-C.},
  title   = {{Rank-normalization, folding, and localization: an improved $\widehat{R}$ for assessing convergence of MCMC (with discussion)}},
  journal = {Bayesian Analysis},
  volume  = {16},
  number  = {2},
  pages   = {667--718},
  year    = {2021}
}

@article{vitelli2018,
  author  = {Vitelli, V. and S{\o}rensen, {\O}. and Crispino, M. and Frigessi, A. and Arjas, E.},
  title   = {{Probabilistic preference learning with the Mallows rank model}},
  journal = {Journal of Machine Learning Research},
  volume  = {18},
  number  = {158},
  pages   = {1--49},
  year    = {2018}
}

@misc{zaki2026,
  author       = {Zaki, M.},
  title        = {{Ballon d'Or 2026 voting breakdown: Harry Kane edges out Kylian Mbapp{\'e} in incredibly tight race as full scores revealed}},
  howpublished = {\emph{Goal}, October 31},
  url          = {https://www.goal.com/en-us/news/ballon-d-or-2026-voting-breakdown-harry-kane-kylian-mbappe-full-scores-revealed/blt251bd61f29e2034a},
  year         = {2026}
}

\clearpage
\setcounter{section}{0}\setcounter{subsection}{0}\setcounter{table}{0}\setcounter{figure}{0}\setcounter{equation}{0}
\renewcommand{\thesection}{S\arabic{section}}
\renewcommand{\thetable}{S\arabic{table}}
\renewcommand{\thefigure}{S\arabic{figure}}
\renewcommand{\theequation}{S\arabic{equation}}
\renewcommand{\theHsection}{S\arabic{section}}
\renewcommand{\theHtable}{S\arabic{table}}
\renewcommand{\theHfigure}{S\arabic{figure}}
\renewcommand{\theHequation}{S\arabic{equation}}
\begin{center}
{\LARGE Supplementary Material}
\end{center}
\addcontentsline{toc}{section}{Supplementary Material}
\noindent References to sections, equations, propositions, tables and figures without the prefix S refer to the main article.

\section{Proofs of the Exact Properties}

\paragraph{Proof of Proposition~\ref{prop:normalization}.}
Let $C=\sigma_t\cap\cS_{tik}$ be the remaining consensus nominees, with $|C|=m$, and let $q=|\cR_t\cap\cS_{tik}|$. Before stage $k$, at most $k-1\le K-1$ outside nominees have been selected, so $q\ge(J_t-K)-(K-1)=J_t-2K+1\ge1$ when $J_t\ge2K$. Summing the choice probabilities over all remaining nominees gives
\[
\frac{\sum_{j\in C}e^{-aV(j)}}{\psi(a;m)}
+q\frac{e^{-am}}{q\psi(a;m)}
=\frac{\sum_{v=0}^{m}e^{-av}}{\psi(a;m)}=1,
\]
because the deviations of the $m$ remaining consensus nominees are $0,\ldots,m-1$. This proves normalization.

As $a\to0$, $e^{-av}\to1$ for every finite $v$, so $\psi(a;m)\to m+1$ and $P(V=v)\to1/(m+1)$. Each remaining consensus nominee consequently has probability $1/(m+1)$. The outside category has the same total probability, and its factor $1/q$ divides that mass equally among the $q$ outsiders. As $a\to\infty$, every term with $v\ge1$ is dominated by the $v=0$ term, so $P(V=0)=1/\psi(a;m)\to1$. \hfill$\square$

\paragraph{Proof of Proposition~\ref{prop:relabel}.}
A relabeling permutes nominee indices but does not change the ordered sequence of choices, which nominees belong to the consensus, or their consensus positions. Hence the number of remaining consensus nominees $m_{tik}$, the number before the selected nominee, and the size of the remaining outside set are unchanged. Therefore $(V_{tik},m_{tik})$ and $|\cR_t\cap\cS_{tik}|$ are invariant.

For fixed deviations, the outside factor does not contain $\eta_k$, $\delta_k$ or $\lambda_{ti}$ and cancels in their likelihood ratios. The remaining factor is $e^{-aV_{tik}}/\psi(a;m_{tik})$, which depends only on the stated deviation pairs. No common nominee identity or shared value of $J_t$ is required for this cancellation. \hfill$\square$

\paragraph{Proof of Proposition~\ref{prop:probability}.}
Setting $v=0$ in \eqref{eq:Vdistribution} gives $\varpi=1/\psi(a;m)$. Setting $a=0$ gives $\psi(0;m)=m+1$. For $m\ge1$,
\[
\frac{d}{da}\log\psi(a;m)
=-\frac{\sum_{v=0}^m v e^{-av}}{\psi(a;m)}=-E_a(V).
\]
Consequently,
\[
\frac{d}{da}\log\varpi(a;m)=E_a(V)>0,
\]
which proves that $\varpi$ is strictly increasing. The deviation distribution is an exponential family with natural statistic $V$ and natural parameter $-a$. Differentiating its mean therefore gives
\[
\frac{d}{da}E_a(V)
=-\left\{\frac{\sum_vv^2e^{-av}}{\psi(a;m)}
-\left(\frac{\sum_vve^{-av}}{\psi(a;m)}\right)^2\right\}
=-\var_a(V).
\]
For $m\ge1$, the distribution assigns positive probability to at least two values, so $\var_a(V)>0$ and the mean is strictly decreasing. Since $a=\lambda_{ti}\theta_{tk}$ and both factors are positive, the same monotonicity holds in either factor. Substituting $m=K-k+1$ and $\lambda=1$ completes the proof. \hfill$\square$

\paragraph{Proof of Proposition~\ref{prop:scale}.}
(i) Under the map, $\log\theta_{1k}$ becomes $\eta_k-\bar u-(\delta_k-\Delta u)/2=\log\theta_{1k}-\log c_1$ and $\log\theta_{2k}$ becomes $\eta_k-\bar u+(\delta_k-\Delta u)/2=\log\theta_{2k}-\log c_2$. Hence the new concentrations are $c_t\lambda_{ti}\,\theta_{tk}/c_t=a_{tik}$. By \eqref{eq:ballot-likelihood}, $L_{ti}$ depends on $(\eta,\delta,\lambda)$ only through $a_{ti1},\ldots,a_{tiK}$, because the deviations, the counts $m_{tik}$ and the outside factors depend only on $\sigma_t$ and the ballot. The likelihood is therefore unchanged. Each $\delta_k$ shifts by $-\Delta u$, so $\delta_k-\delta_l$ is invariant and $\bar\delta$ shifts by $-\Delta u$; each $\log\lambda_{ti}$ shifts by $\log c_t$.

(ii) Under the first specification the stage-$k$ concentration of journalist $i$ is $\lambda_{ti}\,c\,\theta_{tk}=(c\lambda_{ti})\theta_{tk}$. If $\lambda_{ti}\sim\mathrm{Gamma}(\nu_t,\nu_t)$, then $c\lambda_{ti}\sim\mathrm{Gamma}(\nu_t,\nu_t/c)$. The conditional distribution of a ballot given its concentrations is the same under both specifications by \eqref{eq:choice}, and the concentrations have the same joint distribution because conformities are independent across journalists. The ballots therefore have the same distribution.

(iii) $\E(\lambda_{ti}\mid \nu_t)=1$, so $\E(\lambda_{ti}\theta_{tk}\mid\theta_{tk},\nu_t)=\theta_{tk}$. \hfill$\square$

\paragraph{Proof of Remark~\ref{rem:information}.}
By \eqref{eq:Vdistribution}, $\log P(V=v)=-av-\log\psi(a;m)$. The proof of Proposition~\ref{prop:probability} gives $d\log\psi(a;m)/da=-\E_a(V)$, so $d\log P(V=v)/da=\E_a(V)-v$. Since $a=\lambda\exp(\log\theta_{tk})$, $da/d\log\theta_{tk}=a$, and the score for $\log\theta_{tk}$ is $a\{\E_a(V)-V\}$. It has mean zero and variance $a^2\var_a(V)$, which is the Fisher information. The parameter $\delta_k$ enters $\log\theta_{tk}$ with derivative $\mp1/2$ at fixed $\eta_k$, and stage-$k$ deviations are conditionally independent across journalists and editions, so the information about $\delta_k$ is the stated sum. As $a\to0$, $P(V=v)\to1/(m+1)$, so $\var_a(V)\to\{(m+1)^2-1\}/12=m(m+2)/12$ and $a^2\var_a(V)\to0$. At $a=0.01$ and $m=3$, $a^2\var_a(V)=0.000125$ to three significant figures. \hfill$\square$

\paragraph{Proof of Proposition~\ref{prop:null-prior}.}
Conditional on $\omega$, the probability that all $K$ independent indicators are zero is $(1-\omega)^K$. Integrating over the uniform Beta$(1,1)$ density gives
\[
P(\gamma=\bm0)=\int_0^1(1-\omega)^K\,d\omega
=\left[-\frac{(1-\omega)^{K+1}}{K+1}\right]_0^1
=\frac1{K+1}.
\]
More generally, integration yields $P(\sum_k\gamma_k=r)=1/(K+1)$ for $r=0,\ldots,K$. Marginal independence does not hold after integrating over $\omega$, although each indicator has marginal mean $1/2$. \hfill$\square$

\paragraph{Posterior expected false discovery rate (FDR) identity.}
Conditional on the data, $1-\PIP_k=P(\gamma_k=0\mid\cD)$ is the posterior probability that selecting position $k$ is a false discovery. Linearity of expectation gives the expected number of false discoveries $\sum_{k\in\mathcal S}(1-\PIP_k)$. Dividing by the number of discoveries gives \eqref{eq:fdr}. This is an identity for posterior expected loss under the fitted model. It does not require an asymptotic argument, and it does not prove frequentist FDR control under model misspecification.

\section{Numerical and Computational Details}

\subsection{Stable normalizer evaluation}
The implementation evaluates $\log\psi(a;m)$ using
\[
\log\psi(a;m)=\log\{-\operatorname{expm1}(-(m+1)a)\}
-\log\{-\operatorname{expm1}(-a)\}
\]
away from zero. For $a<10^{-4}$, direct evaluation is replaced by the second-order expansion
\[
\log\psi(a;m)\approx
\log(m+1)-\frac{am}{2}+\frac{a^2m(m+2)}{24}.
\]
This avoids cancellation in the geometric-sum formula and preserves the uniform-deviation limit. The same function is used in likelihood evaluation, agreement probabilities, slab calibration, and simulation.

\subsection{Model structure and a worked stagewise example}
\label{supp:sec:worked-example}
\begin{figure}[tbp]
\centering
\resizebox{\textwidth}{!}{%
\begin{tikzpicture}[
  font=\small,
  >=Latex,
  box/.style={draw, rounded corners=2pt, align=center, inner sep=5pt, minimum height=9mm},
  observed/.style={box, draw=blue!65!black, fill=blue!8},
  latent/.style={box, draw=red!65!black, fill=red!7},
  parameter/.style={box, draw=yellow!55!black, fill=yellow!18},
  fixed/.style={box, draw=gray!65, fill=gray!12},
  flow/.style={->, thick, draw=gray!75!black}
]
\node[observed, text width=20mm] (ballot) {\textbf{Ballot}\\$R_{ti}$};
\node[observed, right=10mm of ballot, text width=26mm] (deviation) {\textbf{Deviations}\\$(V_{tik},m_{tik})$};
\node[observed, right=12mm of deviation, text width=62mm] (likelihood) {\textbf{Likelihood}\\$P(V_{tik}=v)\propto e^{-\lambda_{ti}\theta_{tk}v}$};
\node[fixed, right=10mm of likelihood, text width=34mm] (predictive) {\textbf{Replicated juries}\\points, winner, margin};

\node[latent, below=10mm of deviation, text width=26mm] (consensus) {\textbf{Consensus}\\$\sigma_t$};
\node[parameter, anchor=north east, text width=34mm] (theta) at ([xshift=-2mm,yshift=-10mm]likelihood.south) {\textbf{Agreement}\\$\log\theta_{tk}=\eta_k\mp\gamma_k\zeta_k/2$};
\node[parameter, anchor=north west, text width=36mm] (lambda) at ([xshift=2mm,yshift=-10mm]likelihood.south) {\textbf{Conformity}\\$\lambda_{ti}\sim\mathrm{Gamma}(\nu_t,\nu_t)$};

\draw[flow] (ballot) -- (deviation);
\draw[flow] (deviation) -- (likelihood);
\draw[flow] (likelihood) -- (predictive);
\draw[flow] (consensus) -- (deviation);
\draw[flow] (theta.north) -- (theta.north |- likelihood.south);
\draw[flow] (lambda.north) -- (lambda.north |- likelihood.south);
\end{tikzpicture}%
}
\caption{Model structure. Given the consensus $\sigma_t$, each ballot becomes stagewise deviations whose likelihood depends on position agreement $\theta_{tk}$ and journalist conformity $\lambda_{ti}$. Spike-and-slab indicators $\gamma_k$ allow each position to remain unchanged between editions. Blue: data and likelihood; red: consensus; yellow: parameters; gray: predictions.}
\label{supp:fig:ba-model-diagram}
\end{figure}
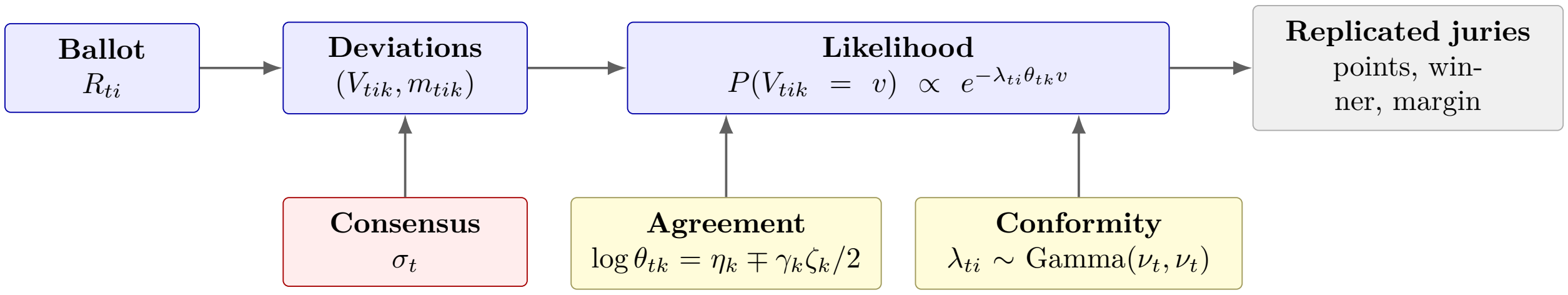

Figure~\ref{supp:fig:ba-model-diagram} summarizes the model of Section~\ref{sec:model}.

Consider a simplified edition with $J=8$ and $K=3$, dropping the subscripts $t$ and $i$, with consensus $\sigma=(A,B,C)$, and ballot $(B,D,A)$, where $D$ is outside the consensus. At stage 1, all three consensus nominees remain, so $m_1=3$. Selecting $B$ skips $A$, giving $V_1=1$. At stage 2, $B$ has been removed, $A$ and $C$ remain in the consensus, and five outside nominees remain. Selecting $D$ therefore gives $m_2=2$, $V_2=2$, and an outside-count factor $1/5$. At stage 3, $A$ and $C$ still remain; selecting $A$ gives $m_3=2$ and $V_3=0$.

If $a_k=\lambda\theta_k$ is the stage-specific concentration, the three probability factors for this ballot are
\[
\frac{e^{-a_1}}{\psi(a_1;3)},\qquad
\frac{e^{-2a_2}}{\psi(a_2;2)}\frac{1}{5},\qquad
\frac{1}{\psi(a_3;2)},
\]
where $\psi$ is defined in Section~\ref{sec:model}. The example shows two important features. First, an outside choice changes neither the identities nor the order of the remaining consensus nominees. Second, the factor $1/5$ belongs to the probability of selecting the particular outside nominee $D$; the total probability of the outside category is obtained by multiplying that factor by the number of available outsiders.

\subsection{Stage-array construction}
For each ballot and candidate consensus, the algorithm maintains a bit set of remaining nominees and a bit set of consensus nominees. At stage $k$, their intersection determines $m_{tik}$. If the selected nominee is in the consensus, the intersection with its preceding consensus mask determines $V_{tik}$. Otherwise, $V_{tik}=m_{tik}$ and the algorithm subtracts the log of the number of remaining outsiders from the ballot log likelihood. The selected nominee is then removed from the remaining set. This reproduces \eqref{eq:deviations} and the complete outside factor exactly.

Consensus moves require fresh stage arrays. Agreement and conformity updates reuse the current arrays, and collapsed indicator calculations evaluate only the corresponding position. Log-sum-exp stabilization is used for the 20 Gauss--Hermite alternative-likelihood terms, preventing overflow when an active contrast is strongly supported.

\subsection{Full conditional updates}
\label{supp:sec:updates}
This section gives the updates summarized in Algorithm~\ref{alg:sampler} of the main article.

\paragraph{Starting values.}
We start each chain from over-dispersed values. The consensus of each edition is a random ordered selection of ten nominees from the fifteen with the most official points. In addition, $\log \nu_t$ is drawn from $N(\log5,0.5^2)$, the conformities are drawn from $\mathrm{Gamma}(\nu_t,\nu_t)$, and $\eta$ is a random walk with $N(0,0.5^2)$ increments started at a draw from the prior of $\eta_1$. Finally, $\omega$, $\gamma$ and $\zeta$ are drawn from their priors, with $\omega$ truncated to $[0.05,0.95]$, and $\tau^2=0.25$. Eight chains use seeds 202600--202607.

\paragraph{Consensus Metropolis updates.}
Each consensus receives ten proposals per iteration. Each proposal is one of four move types, chosen with equal probability. An adjacent swap chooses one of the $K-1$ adjacent pairs and exchanges its elements, and a transposition chooses two distinct positions and exchanges their elements. An in--out exchange chooses one of the $K$ consensus positions and replaces its nominee by a uniformly selected member of the $J_t-K$ outsiders. An insertion chooses two distinct positions, removes the nominee at the source position and inserts it at the destination.
Each move is symmetric under its uniform proposal distribution. The acceptance probability is therefore
\begin{equation}
\min\left\{1,\exp\left(\sum_{i=1}^{n_t}
[\log L_{ti}(\sigma_t^{*},\theta_t,\lambda_{ti})
-\log L_{ti}(\sigma_t,\theta_t,\lambda_{ti})]\right)\right\},
\end{equation}
because the consensus prior is uniform. Both old and candidate likelihoods contain the complete outside factor. After an accepted move, the stagewise arrays are replaced; otherwise, the old arrays are retained.

\paragraph{Journalist conformity updates.}
For each journalist independently, we propose
\[
\lambda_{ti}^{*}=\lambda_{ti}\exp(\epsilon_{ti}),\qquad
\epsilon_{ti}\sim N(0,0.30^2).
\]
The ballot likelihood and Gamma prior give the log acceptance ratio
\begin{align}
r_{ti}={}&\log L_{ti}(\sigma_t,\theta_t,\lambda_{ti}^{*})
-\log L_{ti}(\sigma_t,\theta_t,\lambda_{ti}) \notag\\
&+\nu_t(\log\lambda_{ti}^{*}-\log\lambda_{ti})
-\nu_t(\lambda_{ti}^{*}-\lambda_{ti}).
\end{align}
The term $\nu_t$ multiplying the log increment combines the prior's $\lambda^{\nu_t-1}$ factor with the log-scale proposal Jacobian $\lambda^{*}/\lambda$, and the proposal is accepted with probability $\min(1,e^{r_{ti}})$. Updating every journalist separately avoids a high-dimensional joint acceptance decision.

\paragraph{Dispersion updates.}
Let $u_t=\log \nu_t$, $S_{1t}=\sum_i\log\lambda_{ti}$ and $S_{2t}=\sum_i\lambda_{ti}$. A proposal $u_t^{*}=u_t+\epsilon$ with $\epsilon\sim N(0,0.30^2)$, $\nu_t^{*}=e^{u_t^{*}}$, is accepted with log ratio
\begin{multline*}
n_t\{\nu_t^{*}u_t^{*}-\log\Gamma(\nu_t^{*})\}-n_t\{\nu_tu_t-\log\Gamma(\nu_t)\}
+(\nu_t^{*}-\nu_t)(S_{1t}-S_{2t})\\
-\tfrac12\{(u_t^{*}-\log5)^2-(u_t-\log5)^2\}.
\end{multline*}
The prior is placed on $u_t$, so the symmetric proposal needs no Jacobian.

\paragraph{Scale move.}
Proposition~\ref{prop:scale}(i) of the main article gives a direction in which the likelihood is constant: multiplying every conformity by $c$ and subtracting $\log c$ from every $\eta_k$ leaves all concentrations unchanged. Single-site updates move slowly in this direction because the conformity distribution and the prior of $\eta_1$ fix its position only through all parameters jointly. We therefore add a group move in the sense of \citet{liu2000}: draw $v\sim N(0,0.1^2)$, set $c=e^{v}$, and propose $(c\lambda_1,c\lambda_2,\eta-v\bm1)$ with $\delta$ unchanged. The likelihood ratio is one, so the log acceptance ratio is the log prior ratio plus the log Jacobian $(n_1+n_2)v$:
\[
\sum_{t=1}^{2}\Big\{\nu_tn_tv-\nu_t(c-1)S_{2t}\Big\}
-\frac{(\eta_1-v-\mu_0)^2-(\eta_1-\mu_0)^2}{2\kappa_0^2}.
\]
The random-walk increments of $\eta$ are unaffected by a common shift.

\paragraph{Agreement-profile updates.}
Let $\ell_{tk}(\theta)$ denote the parameter-dependent stage log likelihood summed over journalists in edition $t$, excluding the outside factor. Conditional on the other parameters, the target for $\eta_k$ is
\begin{equation}
\log p(\eta_k\mid\cdot)=
\sum_{t=1}^{2}\ell_{tk}\{\exp(\eta_k+(-1)^t\delta_k/2)\}
+\log p(\eta_k\mid\eta_{-k},\tau^2)+\text{constant},
\end{equation}
where $(-1)^t$ is $-1$ for 2025 and $1$ for 2026, as in \eqref{eq:contrast}. The prior term is
\[
-\frac{(\eta_1-\mu_0)^2}{2\kappa_0^2}
-\frac{(\eta_2-\eta_1)^2}{2\tau^2}
\]
at $k=1$, $-(\eta_K-\eta_{K-1})^2/(2\tau^2)$ at $k=K$, and
\[
-\frac{(\eta_k-\eta_{k-1})^2+(\eta_{k+1}-\eta_k)^2}{2\tau^2}
\]
for interior positions. Each coordinate uses a stepping-out slice sampler with initial width one, at most 30 step-outs in each direction, and at most 100 shrinkage proposals.

\paragraph{Quadrature and exact slab draws.}
Using 20-point Gauss--Hermite nodes $x_h$ and weights $w_h$, we compute
\[
\widehat{\bar L}_{1k}=\sum_{h=1}^{20}\frac{w_h}{\sqrt\pi}
L_{1k}(\sqrt{2}s x_h)
\]
on the log scale with a log-sum-exp stabilization. At the posterior mean state, the resulting local log Bayes factors $\log(\widehat{\bar L}_{1k}/L_{0k})$ agree with a 6,001-point trapezoid integral to within 0.01.
If $\gamma_k$ changes from 0 to 1, $\zeta_k$ is drawn exactly from $p(\zeta_k\mid\gamma_k=1,\cdot)\propto L_{1k}(\zeta_k)\exp\{-\zeta_k^2/(2s^2)\}$ by inverse-distribution sampling on an adaptive grid of 801 points that covers the region where the log density lies within 50 of its maximum. If $\gamma_k$ was already 1, one slice step from the current $\zeta_k$ is used. If $\gamma_k=0$, $\zeta_k$ is set to zero. Both branches leave the joint conditional distribution of $(\gamma_k,\zeta_k)$ invariant. A slice step started at $\zeta_k=0$ after a switch would not, because its starting point is not a draw from $p(\zeta_k\mid\gamma_k=1,\cdot)$.

\paragraph{Conjugate parameter updates.}
The following updates are made after the position indicators and the shared profile have been updated. Conditional on the indicators,
\begin{equation}
\omega\mid\gamma\sim\mathrm{Beta}
\left(1+\sum_{k=1}^{K}\gamma_k,\;1+K-\sum_{k=1}^{K}\gamma_k\right).
\end{equation}
For the random-walk variance,
\begin{equation}
\tau^2\mid\eta\sim\mathrm{IG}
\left(2+\frac{K-1}{2},\;0.5+\frac12\sum_{k=2}^{K}(\eta_k-\eta_{k-1})^2\right),
\end{equation}
where the second entry is the inverse-gamma scale parameter.

\subsection{Posterior prediction, run length and convergence}
\label{supp:sec:prediction-convergence}
For each of 500 posterior predictive replicates, we select a retained posterior draw with replacement and then generate a complete top-10 ballot one stage at a time from \eqref{eq:Vdistribution}. If $V<m$, the corresponding remaining consensus nominee is selected. If $V=m$, one available outside nominee is selected uniformly. This produces valid ballots with no repeated nominee.

We apply three scoring rules: the official vector $15,12,10,8,7,5,4,3,2,1$; equal-weight Borda scores $10,9,\ldots,1$; and plurality, which counts only first places. For reproducibility, scoring ties are resolved by first-place votes and then by nominee index. The same posterior state generates the same-journalists and new-journalists scenarios. For every replicate we store the top-two margin, which gives the predictive intervals and tail probabilities in Figure~\ref{fig:juries}. Positionwise agreement checks use 200 replicated electorates per scenario, and observed agreement is averaged over posterior consensus states before comparison with the replicated distribution.

\paragraph{Run length, convergence, and posterior scalar summaries.}
We ran eight chains of 20,000 iterations from the over-dispersed starting values, discarded 5,000, and retained every fifth draw, giving 3,000 draws per chain and 24,000 in total. We assessed convergence with rank-normalized split-$\hat R$ and bulk and tail effective sample sizes \citep{vehtari2021} for $\eta_k$, $\delta_k$, $\Delta\varpi_k$, the conditional inclusion probabilities, $\omega$, $\tau^2$, $\log \nu_t$, the average log conformity in each edition, the log likelihood, and the Kendall distance of each consensus to the official order. The largest $\hat R$ was below 1.007, and the smallest bulk effective sample size was 966. Monte Carlo standard errors accompany the main summaries. Simulation-based calibration of the complete sampler is reported in Section~\ref{supp:sec:sbc}. Section~\ref{supp:sec:tests} lists the automated tests.

Table~\ref{supp:tab:acceptance} reports acceptance rates by chain. The consensus updates accept fewer proposals in 2026 than in 2025, consistent with a sharper reference ordering. In every retained draw of every chain, the consensus set is the official top ten in both editions and the official winner leads the consensus. The remaining consensus movement concerns ordering within that set. Table~\ref{supp:tab:scalars} gives the posterior intervals for $\omega$, $\tau^2$, the number of sampled active positions, and the dispersion parameters.

The mean number of sampled active positions should not be read as the number of substantively important changes. Many active coefficients can be small, and the posterior expected FDR rule evaluates their inclusion probabilities rather than counting nonzero sampled indicators. Average conformity is close to one in both editions by construction (Proposition~\ref{prop:scale}). The spread of conformity and individual atypical ballots are examined in Section~\ref{sec:atypical}.

\subsection{Convergence diagnostics and Monte Carlo error}
Rank-normalized split-$\hat R$ is the larger of the bulk and folded (tail) potential scale reduction factors, each computed on rank-normalized split chains; bulk and tail effective sample sizes use Geyer's initial monotone sequence applied to the multi-chain autocovariance \citep{vehtari2021}. The implementation is checked against a first-order autoregressive chain with known effective sample size. Monte Carlo standard errors of posterior means use the effective sample size of the draws, and those of interval endpoints use the effective sample size of the corresponding indicator. For $\log_{10}\BF_{10}$ the delta method gives the standard error $\mathrm{se}(\widehat p_{0,\mathrm{post}})/\{\widehat p_{0,\mathrm{post}}(1-\widehat p_{0,\mathrm{post}})\log10\}$.

\subsection{Unit and integration tests}
\label{supp:sec:tests}
All computations use Python 3.12 with NumPy 2.5 and SciPy 1.18; figures use R 4.5 with ggplot2 4.0. Random seeds are fixed in the scripts, so every reported number can be regenerated exactly. Thirteen automated tests accompany the sampler. The first group checks the likelihood: the finite normalizer agrees with its definition and remains stable near $a=0$; a worked ballot produces the expected deviations, remaining-consensus counts and outside factors; and at zero concentration the deviation distribution assigns equal mass to all $m+1$ categories. The second group checks the ballot and proposal generators: simulated ballots contain ten distinct nominees and respect the available-set construction, and consensus proposals always return ten distinct nominees from the edition. The third group checks the sampler updates. The adaptive-grid draw reproduces the mean and standard deviation of a known target. At a fixed real-data position, the stationary distribution of $\zeta_k$ given $\gamma_k=1$ under the $(\gamma_k,\zeta_k)$ update matches the exact conditional mean, standard deviation and $P(\zeta_k<0)$; this test fails when $\zeta_k$ is instead restarted by one slice step from zero, which understates the standard deviation by about 14\%. The scale move leaves the likelihood unchanged and, under a prior-only target, leaves the distribution of $\eta_1$ invariant; this test fails if the Jacobian term is omitted. The update of $\nu_t$ recovers the shape of simulated conformities. The fourth group checks the testing quantities: the estimator \eqref{eq:rb-null} agrees with direct enumeration of all $2^K$ inclusion patterns and reduces to $\prod_k(1-\rho_k)$ for fixed $\omega$, and the prior probability of the global null agrees with numerical integration for Beta and fixed inclusion priors. Finally, short end-to-end runs from the default and over-dispersed starting values return finite arrays of the expected dimensions.
These tests check implementation identities. They do not replace posterior predictive assessment of the fitted model.

\section{Simulation-Based Calibration}
\label{supp:sec:sbc}
Simulation-based calibration \citep{talts2018} checks the complete sampler. If the sampler targets the posterior, the rank of a parameter drawn from the prior among the posterior draws computed from data simulated with that parameter is uniformly distributed. We used 300 replicates. Each replicate draws $\sigma_1$, $\sigma_2$, $\tau^2$, $\eta$, $\omega$, $\gamma$, $\zeta$, $\nu_1$, $\nu_2$ and all conformities from the prior, and simulates 100 ballots per edition with $J=30$ and $K=10$. We then fit one chain of 8,000 iterations, discarding 2,000 and retaining every sixtieth draw, so that each rank lies in $\{0,\ldots,100\}$. We recorded ranks for 38 quantities: $\eta_k$, $\delta_k$ and $\Delta\varpi_k$ for every position, $\omega$, $\log\tau^2$, $\log \nu_t$, the average log conformity in each edition, and the log conformity of one journalist per edition. Ties at exact zeros of $\delta_k$ and $\Delta\varpi_k$ were broken at random.

We assessed uniformity with a ten-bin chi-squared test and a Kolmogorov--Smirnov test for each quantity. No $p$-value fell below the Bonferroni threshold $0.05/38=0.0013$; the smallest was 0.012, for $\eta_4$. Four of the 76 tests gave $p<0.05$, close to the 3.8 expected by chance. The median effective sample size of the 100 retained draws was 89--96 for $\eta_1$, $\delta_1$ and $\omega$, 66--68 for the average log conformity, and 46--51 for $\log \nu_t$. The ranks of $\log \nu_t$ are therefore mildly autocorrelated, yet they show no departure from uniformity. The average posterior probability of the exact true consensus was 0.78 in each edition.

\section{Additional Official Standings}
Table~\ref{supp:tab:official-top10} supplements the top-two analysis with the official top ten from each edition. First-place counts are reconstructed from the validated ballots; points agree with the published standings. The table illustrates why player-by-player year contrasts would be difficult to interpret: only some leading nominees are shared, their candidate fields differ, and a rank change can reflect both performance and nominee composition.

\begin{table}[tbp]
\centering
\caption{Official top-ten standings. Points and first-place votes are computed from the validated ballot matrices.}
\label{supp:tab:official-top10}
\begin{tabular}{rlrrrlrr}
\toprule
\multicolumn{4}{c}{2025} & \multicolumn{4}{c}{2026} \\
\cmidrule(lr){1-4}\cmidrule(lr){5-8}
Rank & Player & Points & First & Rank & Player & Points & First \\
\midrule
1 & Demb\'el\'e & 1,380 & 73 & 1 & Kane & 1,055 & 40 \\
2 & Yamal & 1,059 & 11 & 2 & Mbapp\'e & 1,027 & 23 \\
3 & Vitinha & 703 & 6 & 3 & Yamal & 881 & 13 \\
4 & Salah & 657 & 4 & 4 & Rodri & 726 & 10 \\
5 & Raphinha & 620 & 0 & 5 & Messi & 612 & 6 \\
6 & Hakimi & 484 & 3 & 6 & Kvaratskhelia & 541 & 2 \\
7 & Mbapp\'e & 378 & 1 & 7 & Demb\'el\'e & 418 & 0 \\
8 & Palmer & 211 & 0 & 8 & Haaland & 378 & 0 \\
9 & Donnarumma & 172 & 0 & 9 & Olise & 296 & 1 \\
10 & Nuno Mendes & 171 & 0 & 10 & Fabi\'an Ruiz & 201 & 4 \\
\bottomrule
\end{tabular}
\end{table}

\section{Additional Descriptive, Predictive, and Diagnostic Results}
This section collects numerical tables moved out of the main text to keep the application focused. All entries are unchanged from the underlying data summaries and posterior output.

\begin{table}[tbp]
\centering
\caption{Observed ballot summaries for the official top two. Mean rank is calculated among ballots including the player; omissions are ballots on which the player does not appear.}
\label{supp:tab:top-two-raw}
\begin{tabular}{lrrrrrrr}
\toprule
 & & \multicolumn{3}{c}{Ballots ranking the player} & \multicolumn{2}{c}{Ballots} & Mean \\
\cmidrule(lr){3-5}\cmidrule(lr){6-7}
Player & Points & First & Second & Third & Top 3 & Top 10 & rank \\
\midrule
\multicolumn{8}{l}{2025} \\
Demb\'el\'e & 1,380 & 73 & 15 & 7 & 95 & 100 & 1.49 \\
Yamal & 1,059 & 11 & 38 & 27 & 76 & 100 & 2.83 \\
\midrule
\multicolumn{8}{l}{2026} \\
Kane & 1,055 & 40 & 11 & 13 & 64 & 98 & 3.04 \\
Mbapp\'e & 1,027 & 23 & 24 & 17 & 64 & 97 & 2.96 \\
\bottomrule
\end{tabular}
\end{table}

\begin{table}[tbp]
\centering
\caption{First-place votes by region for the official winner and runner-up. Counts are followed by within-region percentages.}
\label{supp:tab:regional-raw}
\begin{tabular}{llrcc}
\toprule
Year & Region & Ballots & Winner first & Runner-up first \\
\midrule
2025 & Africa & 22 & 14 (63.6\%) & 3 (13.6\%) \\
2025 & Asia & 15 & 11 (73.3\%) & 2 (13.3\%) \\
2025 & Europe & 41 & 30 (73.2\%) & 5 (12.2\%) \\
2025 & North America & 11 & 10 (90.9\%) & 0 (0.0\%) \\
2025 & Oceania & 1 & 1 (100\%) & 0 (0.0\%) \\
2025 & South America & 10 & 7 (70.0\%) & 1 (10.0\%) \\
\midrule
2026 & Africa & 20 & 4 (20.0\%) & 9 (45.0\%) \\
2026 & Asia & 17 & 6 (35.3\%) & 4 (23.5\%) \\
2026 & Europe & 41 & 19 (46.3\%) & 8 (19.5\%) \\
2026 & North America & 11 & 5 (45.5\%) & 0 (0.0\%) \\
2026 & Oceania & 1 & 1 (100\%) & 0 (0.0\%) \\
2026 & South America & 10 & 5 (50.0\%) & 2 (20.0\%) \\
\bottomrule
\end{tabular}
\end{table}

\begin{table}[tbp]
\centering
\caption{Pairwise top-10 Kendall distance among all $\binom{100}{2}=4,950$ ballot pairs per edition. Quantiles describe the pairwise distribution, not uncertainty in a population parameter.}
\label{supp:tab:kendall-raw}
\begin{tabular}{cccc}
\toprule
Year & Mean & Median & 2.5th--97.5th percentiles \\
\midrule
2025 & 0.377 & 0.376 & 0.194--0.567 \\
2026 & 0.383 & 0.375 & 0.182--0.640 \\
\bottomrule
\end{tabular}
\end{table}

\begin{table}[tbp]
\centering
\caption{Posterior predictive probability that the official winner is retained under three scoring rules, and the top-two margin in official points. Borda and plurality use the same-journalists scenario only.}
\label{supp:tab:jury-scenarios}
\begin{tabular}{lrrrrr}
\toprule
 & \multicolumn{3}{c}{Winner retained} & \multicolumn{2}{c}{Margin} \\
\cmidrule(lr){2-4}\cmidrule(lr){5-6}
Scenario & Official & Borda & Plurality & Mean & Observed \\
\midrule
\multicolumn{6}{l}{2025} \\
Same journalists & 0.998 & 0.998 & 1.000 & 237 & 321 \\
New journalists & 0.998 & -- & -- & 235 & 321 \\
\midrule
\multicolumn{6}{l}{2026} \\
Same journalists & 0.982 & 0.956 & 0.994 & 139 & 28 \\
New journalists & 0.976 & -- & -- & 144 & 28 \\
\bottomrule
\end{tabular}
\end{table}

\begin{table}[tbp]
\centering
\caption{Acceptance rates by chain. Consensus columns report ten proposals per edition per iteration; conformity columns average over 100 journalist updates per edition and iteration; $\nu_t$ and scale columns report one proposal per iteration.}
\label{supp:tab:acceptance}
\begin{tabular}{lrrrrrrr}
\toprule
Chain seed & Cons.\ 2025 & Cons.\ 2026 & $\lambda$ 2025 & $\lambda$ 2026 & $\nu_1$ & $\nu_2$ & Scale \\
\midrule
202600 & 6.28\% & 1.94\% & 75.3\% & 77.1\% & 47.1\% & 46.4\% & 38.1\% \\
202601 & 6.33\% & 2.03\% & 75.3\% & 77.1\% & 46.6\% & 45.7\% & 38.5\% \\
202602 & 6.18\% & 1.90\% & 75.3\% & 77.1\% & 46.6\% & 46.6\% & 39.0\% \\
202603 & 6.38\% & 1.87\% & 75.0\% & 76.7\% & 46.9\% & 46.2\% & 38.2\% \\
202604 & 6.27\% & 1.77\% & 75.3\% & 76.5\% & 46.8\% & 46.7\% & 37.5\% \\
202605 & 6.22\% & 1.93\% & 75.5\% & 77.1\% & 46.4\% & 46.9\% & 39.1\% \\
202606 & 6.21\% & 1.98\% & 75.5\% & 77.2\% & 46.6\% & 46.8\% & 38.5\% \\
202607 & 6.34\% & 1.90\% & 75.5\% & 76.7\% & 46.5\% & 46.8\% & 38.4\% \\
\bottomrule
\end{tabular}
\end{table}

\begin{table}[tbp]
\centering
\caption{Posterior summaries of scalar and averaged quantities. Intervals are equal-tail 95\% posterior intervals. Average conformity is close to one by construction (Proposition~\ref{prop:scale}) and is shown only for completeness.}
\label{supp:tab:scalars}
\begin{tabular}{p{0.43\linewidth}ccc}
\toprule
Quantity & Mean & Lower 95\% & Upper 95\% \\
\midrule
Inclusion hyperparameter $\omega$ & 0.658 & 0.152 & 0.986 \\
Random-walk variance $\tau^2$ & 0.842 & 0.249 & 2.415 \\
Number of sampled active positions & 6.889 & 2 & 10 \\
Conformity dispersion $\nu_1$ (2025) & 4.72 & 2.17 & 10.11 \\
Conformity dispersion $\nu_2$ (2026) & 4.02 & 1.94 & 7.98 \\
Coefficient of variation of conformity, 2025 & 0.489 & 0.315 & 0.678 \\
Coefficient of variation of conformity, 2026 & 0.525 & 0.354 & 0.717 \\
Average journalist conformity, 2025 & 1.012 & 0.918 & 1.113 \\
Average journalist conformity, 2026 & 0.987 & 0.889 & 1.088 \\
\bottomrule
\end{tabular}
\end{table}

\begin{figure}[tbp]
\centering
\includegraphics[width=\textwidth]{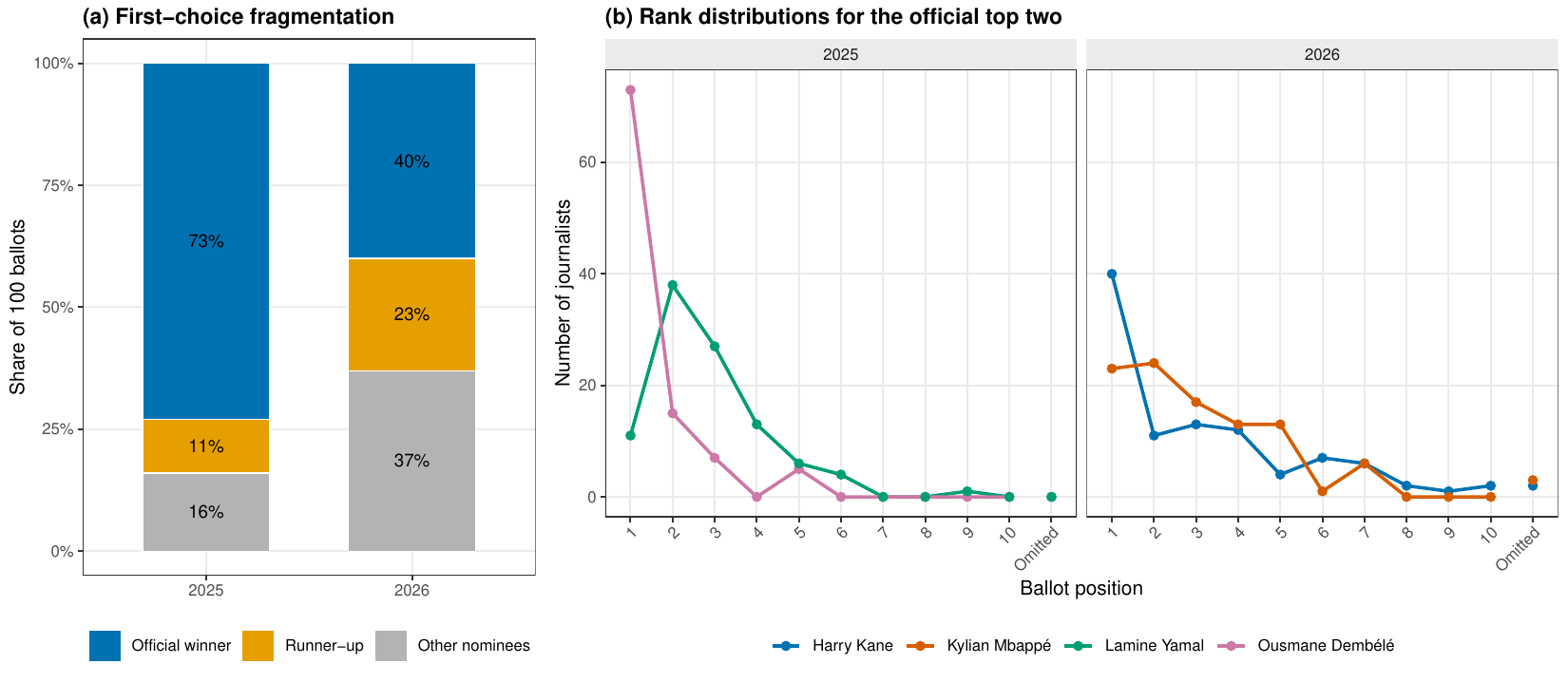}
\caption{Observed ballot fragmentation. Panel (a) divides first places among the official winner, runner-up, and other nominees. Panel (b) gives complete rank distributions for the official top two, including omissions. Both panels were produced with ggplot2; predictive calibration is shown separately in Figure~\ref{fig:juries}.}
\label{supp:fig:expanded-analysis}
\end{figure}

\clearpage
Figure~\ref{supp:fig:expanded-analysis} shows the first-place fragmentation and the complete rank distributions of the official top two that are summarized in Section~\ref{sec:data}.

\section{Prior Sensitivity}
\label{supp:sec:sensitivity}
Table~\ref{supp:tab:sensitivity} repeats the analysis with one prior changed at a time from the baseline. We vary the slab scale through its calibration target, 5 or 20 probability points instead of 10, and through a diffuse value $s=1.5$. We replace the inclusion prior by a fixed $\omega=0.5$, under which the global null has prior probability $2^{-10}$, and by $\omega\sim\mathrm{Beta}(1,10)$, under which it has prior probability $1/2$. We fix the conformity dispersion at $\nu_t=2$, 5 or 20, or centre its hyperprior at $\log2$ or $\log20$. The profile prior uses $\kappa_0=3$ or $\tau^2\sim\mathrm{IG}(2,2)$. Each fit uses four over-dispersed chains of 12,000 iterations, discarding 4,000 and retaining every fourth draw. Bayes factors and inclusion probabilities use \eqref{eq:rb-null} with the corresponding inclusion prior. The largest rank-normalized $\hat R$ across these fits is 1.04, attained by $\log \nu_t$. For the inclusion probability of position 1, this diagnostic is at most 1.021, with bulk effective sample size at least 306.

\begin{table}[tbp]
\centering
\caption{Prior sensitivity. Each row changes one prior from the baseline. All rows, including the baseline, use the four-chain runs described in the text, so the baseline row differs from the eight-chain results in the main article (for example $\log_{10}\BF_{10}=1.56$ and $\PIP_1=0.986$) by Monte Carlo error. The row marked ``version 1'' fixes $\nu_t=5$ in both editions, the specification of the originally submitted analysis; like every other row, it is refitted with the current sampler. In panel (a), $P_0$ is the prior probability of the global null, the Monte Carlo standard error (MCSE) of $\log_{10}\BF_{10}$ is in parentheses, and ``Selected'' is the set of positions chosen at posterior expected FDR 0.05. In panel (b), $\Delta\varpi_1$ is the posterior mean change in first-place agreement with its equal-tail 95\% interval, and ``Shape'' is $P(\delta_1<\bar\delta_{2:6}\mid\cD)$, where $\bar\delta_{2:6}$ is the average of $\delta_2,\ldots,\delta_6$.}
\label{supp:tab:sensitivity}
\begin{tabular}{lrrrrc}
\toprule
\multicolumn{6}{l}{(a) Testing} \\
\midrule
Setting & $P_0$ & $\log_{10}\BF_{10}$ & $\PIP_1$ & $\PIP_2$ & Selected \\
\midrule
Baseline (Section~\ref{sec:model}) & 0.0909 & 1.50 (0.05) & 0.984 & 0.785 & \{1\} \\
$s=0.194$ (5-point target) & 0.0909 & 0.94 (0.02) & 0.935 & 0.731 & $\emptyset$ \\
$s=0.789$ (20-point target) & 0.0909 & 1.51 (0.07) & 0.987 & 0.747 & \{1\} \\
$s=1.5$ & 0.0909 & 1.40 (0.10) & 0.986 & 0.618 & \{1\} \\
$\omega=0.5$ fixed & 0.000977 & 1.65 (0.05) & 0.990 & 0.708 & \{1\} \\
$\omega\sim\mathrm{Beta}(1,10)$ & 0.5 & 1.11 (0.05) & 0.872 & 0.284 & $\emptyset$ \\
$\nu_t=2$ fixed & 0.0909 & 1.78 (0.05) & 0.992 & 0.786 & \{1\} \\
$\nu_t=5$ fixed (version 1) & 0.0909 & 2.08 (0.03) & 0.995 & 0.808 & \{1\} \\
$\nu_t=20$ fixed & 0.0909 & 2.40 (0.01) & 0.997 & 0.836 & \{1\} \\
$\log \nu_t\sim N(\log2,1)$ & 0.0909 & 1.51 (0.06) & 0.984 & 0.785 & \{1\} \\
$\log \nu_t\sim N(\log20,1)$ & 0.0909 & 1.47 (0.11) & 0.983 & 0.791 & \{1\} \\
$\kappa_0=3$ & 0.0909 & 1.57 (0.06) & 0.987 & 0.790 & \{1\} \\
$\tau^2\sim\mathrm{IG}(2,2)$ & 0.0909 & 1.50 (0.05) & 0.985 & 0.782 & \{1\} \\
\bottomrule
\end{tabular}

\medskip

\begin{tabular}{lrrr}
\toprule
\multicolumn{4}{l}{(b) Estimation} \\
\midrule
Setting & $\Delta\varpi_1$ & 95\% interval & Shape \\
\midrule
Baseline (Section~\ref{sec:model}) & $-0.199$ & $(-0.323, -0.061)$ & 0.989 \\
$s=0.194$ (5-point target) & $-0.112$ & $(-0.215, 0.000)$ & 0.942 \\
$s=0.789$ (20-point target) & $-0.243$ & $(-0.382, -0.092)$ & 0.989 \\
$s=1.5$ & $-0.254$ & $(-0.396, -0.097)$ & 0.992 \\
$\omega=0.5$ fixed & $-0.202$ & $(-0.325, -0.073)$ & 0.994 \\
$\omega\sim\mathrm{Beta}(1,10)$ & $-0.173$ & $(-0.317, 0.000)$ & 0.889 \\
$\nu_t=2$ fixed & $-0.224$ & $(-0.353, -0.085)$ & 0.994 \\
$\nu_t=5$ fixed (version 1) & $-0.205$ & $(-0.312, -0.089)$ & 0.995 \\
$\nu_t=20$ fixed & $-0.183$ & $(-0.281, -0.084)$ & 0.997 \\
$\log \nu_t\sim N(\log2,1)$ & $-0.202$ & $(-0.327, -0.054)$ & 0.988 \\
$\log \nu_t\sim N(\log20,1)$ & $-0.195$ & $(-0.317, -0.050)$ & 0.987 \\
$\kappa_0=3$ & $-0.204$ & $(-0.326, -0.062)$ & 0.988 \\
$\tau^2\sim\mathrm{IG}(2,2)$ & $-0.201$ & $(-0.326, -0.056)$ & 0.989 \\
\bottomrule
\end{tabular}
\end{table}

\section{Simulation Study}
\label{supp:sec:simulation}
\subsection{Design}
Table~\ref{supp:tab:simulation-design} lists the scenarios. Each replicate simulates two editions with $n=100$ journalists, $K=10$ positions and $J=30$ nominees unless stated otherwise. Consensus lists are random, nominee labels are unrelated across editions, and conformities are drawn from $\mathrm{Gamma}(5,5)$. The primary agreement profile, D-A, sets $\eta$ to its posterior mean in the application, so that agreement falls close to its floor after position 6, as in the data. The secondary profile, D-B, decreases linearly from $\log2$ to $\log0.3$. We fit the model in Section~\ref{sec:model}, including learned dispersion parameters $\nu_t$, with two chains of 6,000 iterations per replicate, discarding 2,000 and retaining every fourth draw. Each scenario in Table~\ref{supp:tab:simulation-results} has 200 replicates, which gives a Monte Carlo standard error of about 1.5 percentage points for a rate near 5\% or 95\%.

\begin{table}[tbp]
\centering
\caption{Simulation scenarios. All unspecified contrasts are zero.}
\label{supp:tab:simulation-design}
\begin{tabular}{p{0.4\linewidth}p{0.52\linewidth}}
\toprule
Scenario (profiles) & Data-generating process \\
\midrule
S0: no change (D-A, D-B) & $\delta_k=0$ for every $k$. \\
S1a: first place, observed size (D-A) & $\delta_1=-0.585$, the posterior mean in the application. \\
S1c: first place, intermediate (D-A) & $\delta_1=-0.8$, close to the lower 10\% point of the posterior; 100 replicates, used only in Table~\ref{supp:tab:power}. \\
S1d: first place, raw drop (D-A) & $\delta_1=-1.0$, which reproduces on average the observed fall in first-place agreement; 100 replicates, used only in Table~\ref{supp:tab:power}. \\
S1b: first place, large (D-A, D-B) & $\delta_1=-1.5$. \\
S2: contenders (D-A) & $\delta_2=\delta_3=\delta_4=-0.5$. \\
S3: uniform change (D-A, D-B) & $\delta_k=-0.3$ for every $k$. \\
S4: atypical ballots (D-A) & $\delta_k=0$; five 2026 journalists have $\lambda=0.1$. \\
S7: two camps (D-A) & $\delta_k=0$; 40\% of 2026 journalists rank from a consensus with places 1 and 2 exchanged, so the fitted model, which has one consensus per edition, is misspecified. \\
S8: unequal pools (D-A) & $\delta_k=0$; $J_1=30$ and $J_2=40$. \\
\bottomrule
\end{tabular}
\end{table}

\subsection{Results}
\begin{table}[tbp]
\centering
\caption{Simulation results, 200 replicates per row; scenarios are defined in Table~\ref{supp:tab:simulation-design}. The $\BF_{10}$ columns give the proportions of replicates with $\BF_{10}$ above 3 and 10. ``Selected'' gives the proportion selecting position 1 at posterior expected FDR 0.05 and the selection rate averaged over positions with a nonzero contrast. ``Any false'' is the proportion of replicates selecting at least one unchanged position, and FDP is the mean false discovery proportion. Coverage refers to 95\% intervals for $\Delta\varpi_k$ at position 1 and the smallest coverage over positions, and RMSE is the root mean squared error of the posterior mean of $\Delta\varpi_k$, averaged over positions. Binomial Monte Carlo standard errors are at most 0.035.}
\label{supp:tab:simulation-results}
\setlength{\tabcolsep}{3.5pt}
\begin{tabular}{llrrrrrrrrr}
\toprule
 & & \multicolumn{6}{c}{Testing} & \multicolumn{3}{c}{Estimation} \\
\cmidrule(lr){3-8}\cmidrule(lr){9-11}
 & & \multicolumn{2}{c}{$\BF_{10}$} & \multicolumn{2}{c}{Selected} & Any & & \multicolumn{2}{c}{Coverage} & \\
\cmidrule(lr){3-4}\cmidrule(lr){5-6}\cmidrule(lr){9-10}
Scenario & Profile & $>3$ & $>10$ & Pos.~1 & Changed & false & FDP & Pos.~1 & Min & RMSE \\
\midrule
S0 & D-A & 0.035 & 0.000 & 0.000 & -- & 0.000 & 0.000 & 1.000 & 1.000 & 0.011 \\
S0 & D-B & 0.030 & 0.010 & 0.000 & -- & 0.010 & 0.010 & 1.000 & 1.000 & 0.016 \\
S1a & D-A & 0.670 & 0.480 & 0.490 & 0.490 & 0.035 & 0.019 & 0.900 & 0.900 & 0.028 \\
S1b & D-A & 1.000 & 1.000 & 1.000 & 1.000 & 0.060 & 0.030 & 0.600 & 0.600 & 0.035 \\
S1b & D-B & 1.000 & 1.000 & 1.000 & 1.000 & 0.030 & 0.016 & 0.695 & 0.695 & 0.033 \\
S2 & D-A & 0.730 & 0.560 & 0.015 & 0.275 & 0.040 & 0.022 & 0.995 & 0.825 & 0.037 \\
S3 & D-A & 0.275 & 0.135 & 0.045 & 0.017 & 0.000 & 0.000 & 0.765 & 0.765 & 0.042 \\
S3 & D-B & 0.210 & 0.120 & 0.045 & 0.024 & 0.000 & 0.000 & 0.735 & 0.675 & 0.066 \\
S4 & D-A & 0.015 & 0.000 & 0.000 & -- & 0.000 & 0.000 & 1.000 & 1.000 & 0.013 \\
S7 & D-A & 0.050 & 0.010 & 0.000 & -- & 0.000 & 0.000 & 1.000 & 1.000 & 0.014 \\
S8 & D-A & 0.050 & 0.000 & 0.000 & -- & 0.005 & 0.005 & 1.000 & 1.000 & 0.013 \\
\bottomrule
\end{tabular}
\end{table}

Table~\ref{supp:tab:simulation-results} summarizes the 2,200 fits. Under no change (S0), no position was selected in any of the 200 D-A replicates, and a position was selected in 2 of the 200 D-B replicates; $\BF_{10}$ exceeded 3 in 3.5\% and 3.0\% of replicates. Atypical ballots (S4), unequal nominee pools (S8) and two camps (S7) left these rates essentially unchanged: an unchanged position was selected in at most 1 of 200 replicates, and $\BF_{10}$ exceeded 3 in at most 5\%. When only first place changed, another position was also selected in 3.0--6.0\% of replicates, and the mean false-discovery proportion was 0.016--0.030, below the nominal 0.05.

Power depends strongly on the size of the first-place contrast. At the size estimated in the application (S1a, $\delta_1=-0.585$, a change of $-0.21$ in $\varpi_1$), position 1 was selected in 49\% of replicates and $\BF_{10}$ exceeded 3 in 67\%. At $\delta_1=-1.5$ (S1b), position 1 was selected in every replicate under both profiles. The spike-and-slab prior shrinks large contrasts toward zero. The average posterior mean of $\Delta\varpi_1$ was $-0.153$ against a true $-0.206$ in S1a and $-0.402$ against $-0.495$ in S1b under D-A, and 95\% intervals for $\Delta\varpi_1$ covered the true value in 90\% of S1a replicates and in 60\% (D-A) and 69.5\% (D-B) of S1b replicates. At unchanged positions coverage was at least 0.99 in these scenarios. With three changed contenders (S2), positions 2, 3 and 4 were selected in 33.5\%, 29.5\% and 19.5\% of replicates.

\paragraph{Power and comparison with classical tests.}
Table~\ref{supp:tab:power} gives the probability of detecting a first-place change as a function of its size. The model columns use 100 fits for S1c and S1d and the 200 fits of Table~\ref{supp:tab:simulation-results} for S1a and S1b. The classical tests use 200 simulated juries per scenario, regenerated exactly from the simulation seeds. In each simulated edition we compute the share of ballots that select the best remaining nominee in the points order of that edition's simulated ballots, the analogue of the official order, at each position, and compare the two editions with a two-sided two-proportion $z$-test, either at first place alone with level 0.05 or at every position with Bonferroni level 0.005. The raw drop is the mean fall in first-place agreement; it is 33 percentage points in the data.

\begin{table}[tbp]
\centering
\caption{Power to detect a first-place change. ``Model'' columns give the proportions of replicates in which position 1 is selected at posterior expected FDR 0.05, in which $\BF_{10}>3$, and in which an unchanged position is selected (False), and the coverage of the 95\% interval for $\Delta\varpi_1$ (Cover). Bonf.: Bonferroni correction across ten positions. The $z$-test columns give rejection rates at first place.}
\label{supp:tab:power}
\small\setlength{\tabcolsep}{3pt}
\begin{tabular}{lrrrrrrrrr}
\toprule
 & & & & \multicolumn{4}{c}{Model} & \multicolumn{2}{c}{$z$-test} \\
\cmidrule(lr){5-8}\cmidrule(lr){9-10}
Scenario & $\delta_1$ & $\Delta\varpi_1$ & Raw drop & Selected & $\BF_{10}>3$ & False & Cover & Pos.~1 & Bonf. \\
\midrule
S1a & $-0.585$ & $-0.21$ & 0.19 & 0.49 & 0.67 & 0.035 & 0.90 & 0.78 & 0.46 \\
S1c & $-0.8$ & $-0.28$ & 0.25 & 0.92 & 0.99 & 0.03 & 0.87 & 0.95 & 0.77 \\
S1d & $-1.0$ & $-0.34$ & 0.31 & 1.00 & 1.00 & 0.05 & 0.83 & 1.00 & 0.94 \\
S1b & $-1.5$ & $-0.49$ & 0.45 & 1.00 & 1.00 & 0.06 & 0.60 & 1.00 & 1.00 \\
\bottomrule
\end{tabular}
\end{table}

The model's power equals that of the Bonferroni-corrected classical test at the estimated effect and exceeds it at larger effects, because it pools information across positions through $\omega$ and the agreement profile. A single prespecified test is more powerful at the smallest effect, but it answers a narrower question. Power therefore reflects the information in 100 ballots per edition rather than a weakness of the procedure. Interval coverage for $\Delta\varpi_1$ falls as the change grows, from 0.90 to 0.60, because the slab shrinks large contrasts toward zero.

A uniform contrast $\delta_k=-0.3$ (S3) was rarely detected: $\BF_{10}$ exceeded 3 in 28\% (D-A) and 21\% (D-B) of replicates, and no position was selected in more than 4.5\% of them. The posterior mean changes at positions 1--5 were 30--46\% of the true changes. The estimated conformity dispersion of the changed edition also fell, to an average posterior mean of 5.9 against 7.4 for the unchanged edition under D-A, so part of the uniform change was attributed to heterogeneity among journalists. The first-place shape probability $P(\delta_1<\bar\delta_{2:6}\mid\cD)$ averaged 0.38 (D-A) and 0.33 (D-B) under S3, compared with 0.91 under S1a, so a uniform change did not produce spurious evidence that first place stands out.

In the two-camp scenario (S7), 40\% of 2026 journalists ranked from a consensus with the top two exchanged. Averaged over 50 regenerated data sets, this lowered the share of 2026 first places given to the consensus leader from 0.52 under S0 to 0.41. The model selected no position and estimated $\Delta\varpi_1$ at $-0.019$ on average. Because the deviation distribution \eqref{eq:Vdistribution} is an exponential family with sufficient statistic $V$, the agreement parameter responds to the mean stagewise deviation, and exchanging the top two changes that mean little. The model is therefore insensitive to camps of this kind, and its position-level contrasts are not evidence for or against them.

For the application, these results have three implications. False selections were rare under every no-change scenario, including those with atypical ballots, unequal pools and camps. At the effect size estimated for first place, detection is far from certain, although no less likely than with a classical test corrected for ten positions, and it becomes almost certain for somewhat larger changes; the posterior mean and interval for $\Delta\varpi_1$ are likely to understate the magnitude of the change. Finally, the procedure has little power against a small uniform decline, so the conclusion that change is concentrated at first place rests on the shape contrast between positions, and a smaller decline at the other positions cannot be excluded.

\section{Two-Camp Analysis}
\label{supp:sec:camps}
This section gives the details of the two analyses in Section~\ref{sec:camps} of the main article.

\paragraph{Posterior predictive check.}
Let $\mathcal G_1$ and $\mathcal G_2$ be the sets of journalists who ranked the official winner $j_1$ and runner-up $j_2$ first, and let $p_{ij}$ be the official points that journalist $i$ gives nominee $j$, with $p_{ij}=0$ for an unranked nominee. The statistic is
\[
T=\sum_{j\notin\{j_1,j_2\}}\big(\bar p_{1j}-\bar p_{2j}\big)^2,
\]
where $\bar p_{lj}$ is the mean of $p_{ij}$ over $i\in\mathcal G_l$ for $l=1,2$. A large $T$ means that the two first-choice groups rank the remaining nominees differently. For each of 1,000 posterior draws we simulate a complete jury with the same journalists' conformities, form the groups by first choice in the replicated ballots and recompute $T$. The posterior predictive $p$-value is the proportion of replicates with $T$ at least as large as observed. The replicated groups have mean sizes 42.1 and 21.9 in 2026, close to the observed 40 and 23, and 60.9 and 21.0 in 2025, against 73 and 11.

\paragraph{Mixture model.}
Component $g\in\{1,2\}$ of the mixture has a consensus $\sigma_g$, agreement parameters $\theta_{g1},\ldots,\theta_{gK}$ and conformity distribution $\mathrm{Gamma}(\nu_g,\nu_g)$; the likelihood of a ballot under component $g$ integrates its conformity out by quadrature on 64 points equally spaced in $\log\lambda$ between $10^{-3}$ and 30. We maximize the mixture likelihood by the EM algorithm. In each M-step, the consensus of each component is improved by a local search over adjacent swaps, in--out exchanges and insertions, and $(\log\theta_{g1},\ldots,\log\theta_{gK},\log\nu_g)$ are updated by a bounded quasi-Newton method. We start from 22 initial allocations: one splitting journalists by first choice between the official top two, one splitting them by which of the two they ranked higher, and 20 random allocations. In 2026 the best log likelihood was reached from two starts, and two further starts came within 0.5 of it. In 2025 it was reached from one start; the next best was 2.7 lower, which would change the BIC difference from $-142.3$ to $-136.9$ without changing the comparison. The one-component model has $K+1=11$ parameters and the two-component model 23, not counting the consensus orderings, and we compare the two by BIC \citep{kass1995}. Table~\ref{supp:tab:camps} summarizes the fits. The plug-in margin check simulates 1,000 juries of 100 journalists from each fitted model, drawing each journalist's component and conformity afresh.

\begin{table}[tbp]
\centering
\caption{One- and two-component generalized Mallows fits with gamma conformity. $\Delta$BIC is the BIC of two components minus that of one. Margins are medians with 95\% intervals from 1,000 plug-in replicated juries; the observed margins are 321 in 2025 and 28 in 2026; ``Retained'' is the proportion in which the official winner wins.}
\label{supp:tab:camps}
\begin{tabular}{lrrrrr}
\toprule
 & \multicolumn{2}{c}{Log likelihood} & & \multicolumn{2}{c}{Two components} \\
\cmidrule(lr){2-3}\cmidrule(lr){5-6}
Edition & One & Two & $\Delta$BIC & Weights & $\nu_g$ \\
\midrule
2025 & $-2356.5$ & $-2257.7$ & $-142.3$ & 0.56, 0.44 & 2.9, 3.3 \\
2026 & $-2203.2$ & $-2136.3$ & $-78.5$ & 0.54, 0.46 & 17.7, 2.7 \\
\midrule
 & \multicolumn{2}{c}{One component} & & \multicolumn{2}{c}{Two components} \\
\cmidrule(lr){2-3}\cmidrule(lr){5-6}
 & Margin & Retained & & Margin & Retained \\
\midrule
2025 & 250 (138, 374) & 1.00 & & 268 (147, 378) & 1.00 \\
2026 & 136 (11, 260) & 0.96 & & 63 (4, 185) & 0.82 \\
\bottomrule
\end{tabular}
\end{table}

In 2026 the Kane-led component orders the top ten as Kane, Mbapp\'e, Yamal, Rodri, Messi, Kvaratskhelia, Haaland, Olise, Demb\'el\'e and Bellingham, and the Mbapp\'e-led component as Mbapp\'e, Kane, Yamal, Rodri, Messi, Demb\'el\'e, Kvaratskhelia, Fabi\'an Ruiz, Olise and Haaland. In 2025 both components have Demb\'el\'e first and Yamal second and differ in the order of Vitinha, Raphinha and Salah. The mixture fits are maximum likelihood fits compared by BIC, not full Bayesian fits; they serve as a check on the single-consensus model rather than as an alternative analysis.

\end{document}